\documentclass[11pt,a4paper]{article}

\usepackage[left=24mm,right=24mm,top=22mm,bottom=24mm,footskip=12mm]{geometry}
\usepackage[T1]{fontenc}
\usepackage{newtxtext}
\usepackage{amsmath}
\usepackage{newtxmath}
\usepackage{bm}
\usepackage{microtype}
\usepackage{graphicx}
\usepackage{booktabs,multirow,array}
\usepackage{siunitx}
\usepackage{adjustbox}
\usepackage{xcolor}
\usepackage{caption}
\usepackage{titlesec}
\usepackage{placeins}
\usepackage[super,sort&compress]{natbib}
\setcitestyle{super,comma}
\definecolor{linkink}{HTML}{284F66}
\usepackage[colorlinks=true,allcolors=linkink,bookmarksnumbered]{hyperref}
\hypersetup{pdftitle={Schrödingerization as a Quantum Approach to CT-Based Proton Dose Calculation},
  pdfauthor={Mohan Wang, Kaiwen Weng, Zheng Ma, Junpeng Hu, Tingxin Xie, Lei Zhang}}

\graphicspath{{figures/en/}}
\titleformat{\section}{\large\bfseries}{\thesection}{0.6em}{}
\titleformat{\subsection}{\normalsize\bfseries}{\thesubsection}{0.6em}{}
\titlespacing*{\section}{0pt}{2.3ex plus 0.5ex minus 0.2ex}{0.9ex}
\titlespacing*{\subsection}{0pt}{1.8ex plus 0.4ex minus 0.2ex}{0.6ex}
\titlespacing*{\paragraph}{0pt}{1.3ex plus 0.3ex minus 0.2ex}{0.65em}
\makeatletter
\renewcommand{\@maketitle}{%
  \begingroup\centering
  {\fontsize{23}{25}\selectfont\bfseries \@title\par}
  \vspace{11pt}
  {\large \@author\par}
  \vspace{6pt}
  {\small\itshape
    \textsuperscript{1}Shanghai UnitaryLab Quantum Technology Co., Ltd., Shanghai 200240, PR China\\
    \textsuperscript{2}Institute of Natural Sciences, Shanghai Jiao Tong University, Shanghai 200240, PR China\par}
  \vspace{3pt}
  {\footnotesize \textsuperscript{*}Corresponding author\par}
  \endgroup\vspace{12pt}}
\makeatother

\renewenvironment{abstract}{%
  \begin{list}{}{\setlength{\leftmargin}{1.5em}\setlength{\rightmargin}{1.5em}%
    \setlength{\topsep}{0pt}\setlength{\partopsep}{0pt}\setlength{\parsep}{0pt}}%
  \item[]\small{\normalsize\bfseries Abstract}\par\nobreak\vspace{3pt}\noindent\ignorespaces
}{\end{list}\vspace{4pt}}

\title{Schrödingerization as a Quantum Approach\\to CT-Based Proton Dose Calculation}
\author{Mohan Wang\textsuperscript{1}, Kaiwen Weng\textsuperscript{1}, Zheng Ma\textsuperscript{1}, Junpeng Hu\textsuperscript{1,2},\\[2pt]
  Tingxin Xie\textsuperscript{1}, Lei Zhang\textsuperscript{1,2,*}}
\date{}

\begin{document}
\maketitle

\begin{abstract}
Schrödingerization embeds non-unitary transport dynamics into unitary evolution, offering a route to quantum simulation of radiation transport. We numerically validate Schrödingerization for three-dimensional proton dose calculation in patient CT geometries and assess the limits of dose recovery and quantum readout. Our deterministic model of primary proton transport uses the continuous slowing-down and small-angle Fokker--Planck approximations to the linear Boltzmann equation. Across 8,640 beamlets from eight patients, the model's classical steady-state solution reduced the mean absolute error in high-dose regions relative to Geant4 Monte Carlo from 3.13\% with the Hong pencil beam algorithm to 1.81\%. We evaluated Schrödingerization in GPU simulations of 25 cropped beamlets spanning 45.6--180.5~MeV, with up to $3.13\times10^7$ unknowns in the original transport system. For the 20 beamlets at 45.6--72.3~MeV, the median relative $L_2$ dose error was $4.47\times10^{-5}$ against the classical steady-state solution and $3.72\times10^{-7}$ against the classical solution at the same evolution time. For the four beamlets at 133.4--180.5~MeV, longer evolution reduced the finite-time error below $10^{-4}$, but shifting the recovery window toward larger auxiliary-coordinate values amplified the auxiliary-grid error. Our readout analysis shows that the same shift exponentially suppresses the geometric factor in the ideal quantum projection probability. Recovery-window placement therefore constrains both the accuracy of the recovered dose and the efficiency of quantum readout.

\medskip
\noindent{\footnotesize\textbf{Keywords:} proton therapy, dose calculation,
deterministic transport, Schrödingerization, quantum~computing\par}
\end{abstract}

\section{Introduction}
\label{sec:intro}

Proton therapy exploits the distal Bragg peak to concentrate high dose within the target while sparing surrounding normal tissues, making treatment plan quality critically dependent on accurately predicting 3D beamlet dose distributions from patient CT images and beam parameters\cite{paganetti2012range}. Near strongly heterogeneous tissue interfaces such as lung, bone, and air cavities, proton energy loss and lateral scattering are tightly coupled, and existing dose calculation methods face a long-standing trade-off between physical accuracy and computational cost\cite{schuemann2014site,taylor2017pencil,xiao2026doserad}.

Monte Carlo (MC) methods based on Geant4 and TOPAS track primary and secondary particles in heterogeneous tissue and provide reference doses for evaluating other algorithms\cite{agostinelli2003geant4,perl2012topas,schuemann2014site}. GPU and multi-core implementations have accelerated clinical MC calculations\cite{jia2012gpmc,souris2016mcsquare}, although high-precision reference doses remain costly to generate\cite{xiao2026doserad}. Analytical pencil beam algorithms (PBAs), long used in clinical proton planning\cite{farr2021tg185}, use water-equivalent depth and parameterized lateral broadening\cite{hong1996pencil,pedroni2005pencil}. Their assumption of local lateral homogeneity can lead to dose and range errors at tissue interfaces\cite{schuemann2014site,taylor2017pencil}. DoTA predicts dose directly\cite{pastorserrano2022dota}, whereas PyDoseRT Proton applies a learned residual correction to a pencil-beam calculation\cite{zimmermann2026pydosert}. Generalization depends on the training data.

Deterministic transport methods discretize the transport equation in space, direction, and energy and map the resulting angular fluence to voxelwise absorbed dose. In proton transport, continuous slowing down couples to strongly forward-peaked scattering, commonly described by the Fokker--Planck approximation\cite{pomraning1992fokker,borgers1996accuracy}. Previous deterministic proton models use phase-space marching and pencil-beam superposition\cite{sandison1997extension,sandison2000loss}, one-dimensional energy transport with adjoint analysis\cite{burlacu2023deterministic}, coupled space--energy discretizations\cite{vassiliev2025boltzmann,ashby2026characteristic}, or low-rank phase-space approximations\cite{stammer2025highorder}. In our continuous slowing-down and small-angle Fokker--Planck (CSDA--FP) model, explicit discretization of 3D space, direction, and energy yields a sparse system $L\psi=b$ and a dose map $d=R\psi$ shared by the classical and quantum solvers.

Previous studies of quantum radiation transport have compiled one-dimensional photon lattice Boltzmann updates into quantum circuits\cite{igarashi2024rte} or used one-dimensional quantum random walks to estimate proton penetration-depth probabilities\cite{chung2026quantumwalk}. Extending this work to 3D voxelwise dose in heterogeneous anatomy requires solving the transport system on patient CT geometries. Schrödingerization uses an auxiliary coordinate to map non-unitary evolution into Hamiltonian simulation\cite{jin2024schrodingerization,jin2023schrodingerization_pra} and has been extended to inhomogeneous sources\cite{jin2025inhomogeneous}, Fokker--Planck equations\cite{jin2026fokkerplanck}, and multiscale linear transport\cite{he2025multiscale}. This formulation allows unitary simulation of the relaxation toward the steady-state dose. Its computational cost also depends on operator loading, evolution time, circuit depth, and readout\cite{aaronson2015fineprint,montanaro2016fem}.

\begin{figure}[!tbp]
  \centering
  \includegraphics[width=\linewidth]{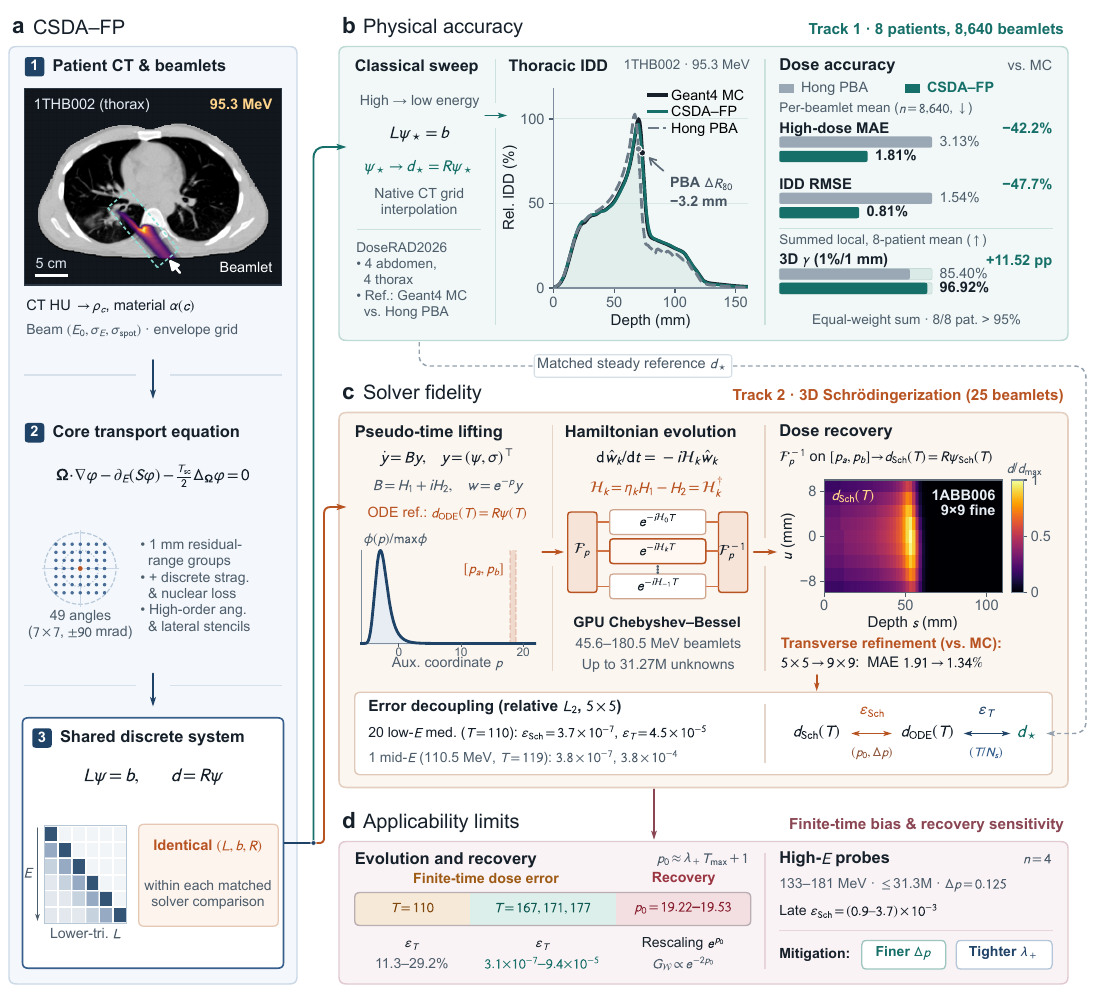}
  \caption{Validation of 3D proton dose calculation and Schrödingerization using CT images and reference data from SynthRAD2025 and DoseRAD2026\cite{thummerer2025synthrad,xiao2026doserad}. Panel~a shows the CSDA--FP proton transport model and the discrete system shared by both solvers. Panel~b shows the physical accuracy evaluation in Track~1, which covers 8,640 beamlets from eight patients. Panel~c shows the solver fidelity evaluation for the 25 cropped beamlets in Track~2. Panel~d shows the finite-time bias $\varepsilon_T$, recovery boundaries, and projection weights $G_{\mathcal W}$ for four high-energy, deep-seated beamlets.}
  \label{fig:workflow}
\end{figure}

We tested the physical accuracy of the CSDA--FP model against Geant4 MC, with Hong PBA as the baseline, for 8,640 beamlets from eight DoseRAD2026 patients\cite{xiao2026doserad,doserad2026pba} (Fig.~\ref{fig:workflow}). For 25 cropped beamlets, we compared GPU simulations of Schrödingerization with matched-time and steady-state solutions of the same discrete system to determine which errors arose from recovery and which from finite evolution time. We also examined how the position of the recovery window affects numerical accuracy and the probability of quantum readout.

\section{Methods}
\label{sec:methods}

\subsection{Dataset}
\label{sec:data}
We used proton dose data from the public DoseRAD2026 training set\cite{xiao2026doserad,xiao2026doserad_zenodo}. The 75-patient training set includes 36 abdominal cases and 39 thoracic cases. The CT and MR images originated in SynthRAD2025\cite{thummerer2025synthrad}. DoseRAD2026 deformably registered the CT images to the MR images and supplied beam parameters and an MC reference dose for each beamlet\cite{xiao2026doserad}. We used the patient CT images and beam parameters as inputs and the corresponding 3D MC proton dose distributions as the physical reference. The CT voxel spacing is 1, 1, and 3~mm in the left--right, anterior--posterior, and head--foot directions, respectively. During preprocessing, DoseRAD2026 set CT voxels outside the intersection of the CT and MR body masks to $-1024$~HU. The simulated dose was set to zero outside the body contour derived from the deformed CT\cite{xiao2026doserad}.

Each patient has 36 coplanar beam directions spaced at gantry angle intervals of $10^\circ$. Each direction comprises 15 parallel rays in a $5\times3$ array, with two energy layers per ray, giving 1080 beamlets per patient. The source lies 1000~mm upstream of the target, and each ray lies in an axial CT plane. The 85 tabulated nominal energies $E_0$ span 31.73--200.80~MeV. DoseRAD2026 generated the reference doses with Geant4 11.0.3, tracking $10^6$ primary protons per beamlet\cite{xiao2026doserad,agostinelli2003geant4}. The released simulator selects the \texttt{QGSP\_BIC\_EMV} physics list\cite{doserad2026materials}. Both incident proton energy and transverse position follow Gaussian distributions. The energy spread $\sigma_E$ ranges from 0.78 to 6.11~MeV and the transverse spot width $\sigma_{\mathrm{spot}}$ from 4.00 to 7.99~mm\cite{xiao2026doserad}. The reference values are absolute absorbed doses in Gy.

To convert native CT values to mass density, DoseRAD2026 provides a piecewise linear HU--density calibration curve with ten anchor points in the released beam parameter file\cite{xiao2026doserad_zenodo}. It spans $-1024$ to $4000$~HU and corresponding mass densities of $1.20\times10^{-3}$--$3.70~\mathrm{g/cm^3}$.

\subsection{CSDA--FP model and discretization}
\label{sec:rte}
We model primary proton transport in heterogeneous patient tissue using the steady-state Boltzmann--Fokker--Planck equation under the CSDA for energy loss and the small-angle FP approximation for multiple Coulomb scattering\cite{pomraning1992fokker,borgers1996accuracy}. This equation approximates the energy-dependent linear Boltzmann transport equation. A continuous slowing-down term describes mean proton energy loss, and an angular diffusion term approximates the difference between elastic in-scattering and out-scattering in the small-angle limit\cite{stammer2025highorder}. Let $\varphi(\bm r,E,\bm\Omega)$ denote the proton angular fluence at position $\bm r$, kinetic energy $E$, and unit propagation direction $\bm\Omega$. We express the linear stopping power $S(\bm r,E)$ in $\mathrm{MeV/cm}$ and the projected angular scattering power $T_{\mathrm{sc}}(\bm r,E)$ in $\mathrm{cm}^{-1}$. With $\Delta_{\bm\Omega}$ denoting the angular Laplacian, the continuous transport equation is\cite{moujaes2026realizability}
\begin{equation}
 \bm\Omega\cdot\nabla\varphi
 -\frac{\partial}{\partial E}(S\varphi)
 -\frac{T_{\mathrm{sc}}}{2}\Delta_{\bm\Omega}\varphi=0.
 \label{eq:bfp}
\end{equation}
To account for Bragg peak broadening and the loss of primary protons through inelastic nuclear reactions, we incorporate semi-empirical models of range straggling and nuclear attenuation into each discrete transport step.

\paragraph{Beam coordinates, domain, and materials.}
In the coplanar DoseRAD2026 geometry described in Section~\ref{sec:data}, each ray lies in an axial CT plane. For each beamlet, the unit vector $\bm e_s$ from source to target is therefore orthogonal to the patient's head--foot axis $\bm e_z$. The transverse unit vector $\bm e_u=\bm e_z\times\bm e_s$ lies in the axial CT plane and completes the right-handed beam coordinate system $(s,u,z)$, with $u=z=0$ on the beam axis. We measure the longitudinal coordinate $s$ from the beamlet source when defining the domain and report depth profiles within the grid relative to the domain entrance.

The transverse half-width $H_\perp$ and the range budget in water $R_{\mathrm{budget}}$ are
\[
\begin{aligned}
H_\perp &= \max(20~\mathrm{mm},\,3.2\sigma_{\mathrm{spot}}),\\
R_{\mathrm{budget}}
&= 1.15\,R_{\mathrm B}(E_0+4\sigma_E)+5~\mathrm{mm}+\Delta r,
\end{aligned}
\]
where $R_{\mathrm B}(E)=0.022\,E^{1.77}~\mathrm{mm}$ is Bortfeld's range estimate in water\cite{bortfeld1997analytical} and $\Delta r$ is the residual-range group spacing. Along parallel lines through cell centers and faces throughout the transverse window, we locate the earliest non-background CT sample ($\mathrm{HU}>-1000$) and the deepest such sample for which the accumulated water-equivalent thickness is at most $R_{\mathrm{budget}}$. We extend these bounds by 3~mm upstream and 15~mm distally, add one longitudinal sampling step at each end, and round outward to the grid boundaries. The resulting source-to-entrance distance is $s_{\min}$.
Appendix~\ref{app:longitudinal-domain} compares domain-selection rules and examines sensitivity to domain expansion.

The Cartesian grid spacings along $(s,z,u)$ are $(h_s,h_z,h_u)$. The main patient evaluation uses $(2,3,2)~\mathrm{mm}$, with head--foot cell centers aligned to the native CT slices. Within each cell $c$, we average trilinear samples of HU and calibrated density at $2\times1\times4$ points to determine the material class $\alpha(c)$ and mass density $\rho_c$, respectively. We precomputed mass stopping powers and mass radiation lengths $X_{0,\alpha}$ with Geant4 11.4.1\cite{agostinelli2003geant4} using \texttt{G4EmStandardPhysics\_option1} and unrestricted electronic stopping power. The tables span 1601 energy nodes from 0.001 to 250~MeV for 86 tissue classes, water, and air. Integrating the reciprocal mass stopping power gives the CSDA mass range $\mathcal R_\alpha(E)$. Appendix~\ref{app:transport-discretization} gives the HU intervals and material assignments.

\paragraph{Energy groups, range straggling, and nuclear attenuation.}
All tissues share an energy grid defined by the CSDA residual range $r_w(E)=\mathcal R_w(E)/\rho_w$ in homogeneous water of density $\rho_w=1~\mathrm{g/cm^3}$. The range nodes are uniformly spaced by $\Delta r$, and the representative energy $E_j$ of group $j$ satisfies
\[
  r_j=r_w(E_j)=j\,\Delta r,\qquad j=1,\ldots,J,
\]
with a separate stopped state $j=0$. The nominal energy and energy spread of each beamlet determine the number of groups $J$ such that the highest node covers $E_0+4.5\sigma_E+0.5~\mathrm{MeV}$. We use $\Delta r=1~\mathrm{mm}$ for the main patient evaluation.

In the forward small-angle scheme, a proton of kinetic energy $E_j$ traveling in direction $m$ traverses a cell $c$ of longitudinal thickness $h_s$ and material $\alpha=\alpha(c)$. The path length in direction $m$ is $\ell_m=h_s/\Omega_{m,s}$, and the geometric outflow coefficient is $a_m=1/\ell_m=\Omega_{m,s}/h_s$ in $\mathrm{cm}^{-1}$. We subtract the mass thickness $\rho_c\ell_m$ traversed along the characteristic from the initial mass range and truncate the result at zero. The CSDA exit energy $E_{\mathrm{out}}^{*}$ then satisfies\cite{vassiliev2025boltzmann}
\[
  \mathcal R_\alpha(E_{\mathrm{out}}^{*})
  =\bigl[\mathcal R_\alpha(E_j)-\rho_c\ell_m\bigr]_+,
  \qquad [x]_+=\max(x,0).
\]
We recover $E_{\mathrm{out}}^{*}$ by inverting the range table for material $\alpha$ and convert it to the residual range in water, $r_{\mathrm{out}}=r_w(E_{\mathrm{out}}^{*})$. If the right-hand side is zero, the proton stops in the cell.

To model range straggling in the discrete energy-group transfer, we use Bortfeld's empirical relation for water, $\sigma_R(r)=0.012\,r^{0.935}$, with both $r$ and $\sigma_R$ in cm\cite{bortfeld1997analytical,vanstalle2018analytical}. We approximate the increment in range variance as
\[
  \delta\sigma_R^2
  =\sigma_R^2(r_j)-\sigma_R^2(r_{\mathrm{out}}).
\]
Two-point interpolation introduces a numerical variance of up to $\Delta r^2/4$. To avoid double counting this contribution to range straggling, we select a two-point, three-point, or Gaussian stencil according to the target variance. The transfer weights satisfy $w_k\ge0$ and $\sum_{k=0}^j w_k=1$, with zero-range contributions collected in the stopped state $j=0$. Appendix~\ref{app:transport-discretization} gives the stencils and boundary treatment.

We account for primary proton attenuation due to inelastic nuclear reactions using the fraction that survives each step. In terms of the residual ranges in water at cell entry and exit, the survival fraction is\cite{bortfeld1997analytical,kelleter2020mathematical}
\[
  P=\frac{1+\beta r_{\mathrm{out}}}{1+\beta r_j},
  \qquad \beta=0.012~\mathrm{cm}^{-1}.
\]
The energy-group transfer weights for downstream propagation are therefore $W_{k\leftarrow j,cm}=P w_k$ for $1\le k\le j$. An inelastic reaction removes a fraction $1-P$ of the primaries. For each removed proton, the model deposits a fixed fraction $\gamma=0.6$ of its kinetic energy at the time of reaction in the current cell\cite{bortfeld1997analytical,kelleter2020mathematical}. It treats the rest as escaping energy and omits explicit secondary-particle transport. Appendix~\ref{app:transport-discretization} gives the formula for energy deposition per particle.
\paragraph{Small-angle scattering and spatial propagation.}
To capture angular broadening due to multiple small-angle scattering, we use $7\times7=49$ forward discrete directions around the beam axis. The transverse direction cosines are $\theta_u,\theta_z\in\{0,\allowbreak\pm0.03,\allowbreak\pm0.06,\allowbreak\pm0.09\}$, with spacing $\Delta\theta=0.03$, corresponding to approximately 30~mrad. The unit vector for direction $m$ is $\bm\Omega_m=\theta_u\bm e_u+\theta_z\bm e_z+\sqrt{1-\theta_u^2-\theta_z^2}\,\bm e_s$, with $\Omega_{m,s}>0$. In cell $c$ and energy group $j$, we evaluate $T_{\mathrm{sc}}(\bm r_c,E_j)$ in Eq.~\eqref{eq:bfp} using the local Fermi--Rossi dependence on radiation length and momentum\cite{kanematsu2008alternative}. We use a $13.6$~MeV scattering scale\cite{lynch1991approximations} and omit the logarithmic thickness correction, giving
\[
  \kappa_{cj}
  =\frac{\rho_c}{X_{0,\alpha(c)}}
   \left[\frac{13.6}{(pv)(E_j)}\right]^2,
  \qquad
  (pv)(E)=\frac{E(E+2m_pc^2)}{E+m_pc^2},
\]
where $(pv)(E)$ and the proton rest energy $m_pc^2=938.272~\mathrm{MeV}$ are expressed in MeV, and $\kappa_{cj}$ has units of $\mathrm{cm}^{-1}$. In the small-angle approximation, the angular diffusion matrix $Q\approx\frac{1}{2}(\partial_{\theta_u}^2+\partial_{\theta_z}^2)$ incorporates the factor of $1/2$ in Eq.~\eqref{eq:bfp}. We use fourth-order, five-point centered differences in both $\theta_u$ and $\theta_z$, with reflecting boundary conditions at the edges of the angular window. The resulting angular diffusion matrix $Q$ is symmetric and satisfies $-Q\succeq0$.

The updated direction determines the proton's position in the next depth layer. On crossing a layer of thickness $h_s$, a proton in direction $m$ undergoes transverse displacements $\delta u=h_s\Omega_{m,u}/\Omega_{m,s}$ and $\delta z=h_s\Omega_{m,z}/\Omega_{m,s}$, subject to $|\delta u|\le h_u$ and $|\delta z|\le h_z$. We use cubic four-point Lagrange interpolation operators $\mathcal I_u,\mathcal I_z$ along the two transverse axes and distribute the fluence to the next layer with the additive splitting stencil $\mathcal P_\perp=\mathcal I_u+\mathcal I_z-I$. Multiplying its weights by the outflow coefficient $a_m$ gives the spatial propagation coefficients $C_{c'\to c,m}$ in $\mathrm{cm}^{-1}$. Both the fourth-order angular differences and four-point transverse Lagrange interpolation contain some negative weights, so the discrete fluence and dose can take small negative values in low-dose regions. We apply vacuum outflow conditions on all spatial boundaries and discard contributions that fall outside the domain. For comparison, we retain the same energy-transfer and deposition models in a 26-direction full-sphere upwind scheme (Appendices~\ref{app:water-validation} and~\ref{app:solver-config}).

\paragraph{Incident boundary source.} We correct the Gaussian entrance spectrum ($E_0\pm4\sigma_E$) for energy loss along the upstream air path $s_{\min}$. Air scattering adds $\sigma_{\mathrm{air}}^2=T_{\mathrm{sc,air}}s_{\min}^3/3$ to the nominal spot variance, using the scattering power at the mean energy along the air path\cite{kanematsu2008alternative}. We normalize the source to $10^6$ primary protons, discard the Gaussian tails outside the transverse window without renormalization, and inject the resulting fluence through the entrance faces in the beam-axis direction. Appendix~\ref{app:transport-discretization} defines the discrete source $b_{jcm}$.

\paragraph{Discrete transport system and dose mapping.}
Let $\psi_{jcm}$ denote the proton fluence in cell $c$ integrated over energy group $j$ and angular bin $m$, expressed in $\mathrm{proton/cm^2}$. At steady state, the geometric outflow from each state $(j,c,m)$ equals the sum of the boundary inflow, inflow from upstream cells, and net contribution from angular scattering within the cell,
\begin{equation}
 a_m\psi_{jcm}
 =
 b_{jcm}
 +\sum_{c'}\sum_{k\ge j}
 C_{c'\to c,m}\,
 W_{j\leftarrow k,c'm}\,\psi_{kc'm}
 +\kappa_{cj}\sum_n Q_{mn}\psi_{jcn}.
 \label{eq:discrete-balance}
\end{equation}
Each term has units of $\mathrm{proton/cm^3}$. The spatial coefficient $C_{c'\to c,m}$ already includes $a_m$, and the transfer weight $W_{j\leftarrow k,c'm}$ includes the primary survival fraction $P$.

Moving all terms involving unknown fluences to the left and assembling all states gives the sparse linear system $L\psi=b$. Its dimension $N=N_cN_EN_\Omega$ is the product of the numbers of spatial cells, energy groups, and directions. Because protons remain in the same energy group or move to a lower group at each step, ordering the unknowns by decreasing energy makes $L$ block lower triangular. In the 49-direction forward scheme, within-group spatial coupling in low-density media such as air or lung proceeds only from one depth layer to the next. The classical steady-state solver thus sweeps the groups in descending energy order, using forward substitution in depth within each group and directly inverting the $49\times49$ angular block in each cell. The block structure described in Appendix~\ref{app:transport-discretization} eliminates the need for an outer iteration.

For a proton entering cell $c$ in energy group $j$ and direction $m$, let $\epsilon^{\mathrm{dep}}_{jcm}$ denote the mean deposited energy in MeV. It includes energy lost to slowing down and local deposition from nuclear reactions. Since $\psi_{jcm}$ is the bin-integrated fluence and $a_m\psi_{jcm}$ has units of $\mathrm{proton/cm^3}$, summing the deposited energy per unit volume over energy groups and directions and dividing by the mass density $\rho_c$ gives the absorbed dose in Gy for cell $c$,
\begin{equation}
 D_c
 =\frac{C_{\mathrm{Gy}}}{\rho_c}
   \sum_{j,m}a_m\psi_{jcm}\epsilon^{\mathrm{dep}}_{jcm},
 \label{eq:dose}
\end{equation}
where $C_{\mathrm{Gy}}=1.602176634\times10^{-10}~\mathrm{Gy\cdot g/MeV}$ converts $\mathrm{MeV/g}$ to Gy\cite{bipm2019si}. Collecting the cell doses in the vector $d$ gives the linear mapping $d=R\psi$. The classical group-by-group steady-state solver and the Schrödingerization solver in Section~\ref{sec:schrodinger} use identical $L$, $b$, and $R$.

\subsection{Schrödingerization solver}
\label{sec:schrodinger}

\paragraph{Auxiliary-time evolution and source homogenization.}
Material densities in patient CT span several orders of magnitude, from air to dense bone and the highest-density material class. The angular scattering coefficient $\kappa_{cj}\propto\rho_c/[X_{0,\alpha(c)}(pv)^2]$ also increases sharply in the low-energy groups. As a result, the positive diagonal entries $a_m-\kappa_{cj}Q_{mm}>0$ of $L$ vary widely, making direct time integration with $-L$ severely stiff. We therefore set $D_L=\operatorname{diag}(L)$ and apply Jacobi row scaling to obtain
\begin{equation}
 \frac{\mathrm d\psi}{\mathrm dt}=A\psi+g,
 \qquad
 A=-D_L^{-1}L,\quad g=D_L^{-1}b,
 \qquad \psi(0)=0,
 \label{eq:pseudo}
\end{equation}
where all diagonal entries of $A$ equal $-1$. This scaling removes the diagonal stiffness across materials and energy groups and makes $t$ a dimensionless auxiliary time. In the 49-direction forward small-angle scheme, every spatial propagation step advances to the next depth layer. Ordering the unknowns by depth layer therefore gives $L$ a block lower-triangular structure. Its diagonal blocks are the angular coupling matrices $M_{cj}=\operatorname{diag}(a_m)-\kappa_{cj}Q$ for each spatial cell and energy group. Under the reflecting boundary conditions in Section~\ref{sec:rte}, the angular diffusion matrix $Q$ is symmetric negative semidefinite, and the geometric outflow coefficients satisfy $a_m>0$. Each $M_{cj}$ is therefore symmetric positive definite. After Jacobi scaling, each diagonal block of $A$ is similar to a symmetric negative definite matrix, so all eigenvalues of $A$ have strictly negative real parts. The steady-state solution $\psi_\star=L^{-1}b$ is thus unique, and
\[
 \psi(T)-\psi_\star=e^{AT}\bigl(\psi(0)-\psi_\star\bigr)
 \longrightarrow 0 \qquad (T\to\infty).
\]
Because transport advances one depth layer per spatial step, the finite-time convergence bound depends on the number of layers $N_s$ as well as their internal decay and coupling (Appendix~\ref{app:transport-discretization}, Eq.~\eqref{eq:forward-decay}). We therefore compare beamlets of different depths using $T/N_s$.

Adapting the source augmentation of Jin et al.\ to our constant source $g$\cite{jin2025inhomogeneous}, we introduce one constant auxiliary scalar and rewrite Eq.~\eqref{eq:pseudo} as an $(N+1)$-dimensional homogeneous linear system,
\begin{equation}
 \begin{aligned}
 y(t)&=
 \begin{pmatrix}\psi(t)\\ \sigma\end{pmatrix},
 &
 \frac{\mathrm dy}{\mathrm dt}&=By,
 &
 B&=
 \begin{pmatrix}
 A & g/\sigma\\
 0 & 0
 \end{pmatrix},
 \\
 y(0)&=
 \begin{pmatrix}0\\ \sigma\end{pmatrix},
 &
 \sigma&=\max\{1,\|g\|_2\max(1,T_{\max})\},
 \end{aligned}
 \label{eq:homog}
\end{equation}
where $T_{\max}$ is the latest output time. The auxiliary scalar remains equal to $\sigma$ throughout the evolution, so augmentation leaves the trajectory of the physical component $\psi(t)$ unchanged. Including $\max(1,T_{\max})$ in the scale factor $\sigma$ bounds the source coupling norm by $\|g\|_2/\sigma\le1/\max(1,T_{\max})$. The contribution of this coupling to the propagation distance along the auxiliary coordinate therefore remains of order one over the full interval $[0,T_{\max}]$.

\paragraph{Fourier-mode evolution.}
Following the Schrödingerization framework\cite{jin2024schrodingerization,jin2023schrodingerization_pra}, we decompose the augmented matrix $B$ into its Hermitian and skew-Hermitian parts,
\[
 B=H_1+iH_2,\qquad
 H_1=\frac{B+B^\dagger}{2},\qquad
 H_2=\frac{B-B^\dagger}{2i},
\]
where $H_1$ and $H_2$ are both Hermitian. Here $B$ is real, so $B^\dagger=B^\top$, $H_1$ is real symmetric, and $H_2$ is purely imaginary and Hermitian. Let $H_A=(A+A^\top)/2$ denote the symmetric part of the physical block. Source augmentation couples the nonzero column $g/(2\sigma)$ to a zero diagonal entry, so the augmented Hermitian part $H_1$ has a positive eigenvalue even if $H_A$ is negative definite. We place the recovery window using a spectral upper bound $\lambda_+$ satisfying $\lambda_{\max}(H_1)\leq\lambda_+$. For the three-dimensional cases, we use either the standard Gershgorin bound or its positively weighted form, both described in Appendix~\ref{app:schrodinger-discretization}.

Introducing an auxiliary coordinate $p$ and applying the warped phase transformation $w(t,p)=e^{-p}y(t)$ in the region of valid recovery gives the linear hyperbolic partial differential equation in $(t,p)$ corresponding to Eq.~\eqref{eq:homog},
\begin{equation}
 \partial_t w
 =-H_1\partial_p w+iH_2w,
 \label{eq:warped}
\end{equation}
whose characteristic speeds along $p$ are given by the eigenvalues of $H_1$ and lie in $[\lambda_-,\lambda_+]$. We discretize the finite auxiliary interval $[p_{\min},p_{\max})$ with $N_p$ equally spaced points, using a target spacing $\Delta p$ and rounding the grid size up to a length suitable for the fast Fourier transform. A discrete Fourier transform in $p$ decouples Eq.~\eqref{eq:warped} into $N_p$ independent Schrödinger equations,
\begin{equation}
 \frac{\mathrm d\widehat w_k}{\mathrm dt}
 =-i\mathcal H_k\widehat w_k,
 \qquad
 \mathcal H_k=\eta_kH_1-H_2
 =\mathcal H_k^\dagger,
 \label{eq:schrodinger}
\end{equation}
where $\eta_k=2\pi k/(p_{\max}-p_{\min})$ are the discrete Fourier frequencies in the standard signed ordering, with $k\in\{-\lfloor N_p/2\rfloor,\ldots,\lceil N_p/2\rceil-1\}$.

We simulate Eq.~\eqref{eq:schrodinger} on classical CPUs or GPUs, retaining all $N_p$ Fourier modes and all $N+1$ augmented degrees of freedom. We exploit conjugate symmetry and propagate the independent modes with a Chebyshev--Bessel expansion (Appendix~\ref{app:schrodinger-discretization}).

\paragraph{State recovery and dose mapping.}
On the finite auxiliary interval $[p_{\min},p_{\max})$, we set $w(0,p)=\phi(p)y(0)$. The initial profile $\phi(p)$ equals $e^{-p}$ exactly on $[0,p_{\max}-6]$ and tapers to zero with $C^7$ smoothness over a width of 6 at each end, with $p_{\min}=-6$. Because the characteristic speeds of Eq.~\eqref{eq:warped} lie in $[\lambda_-,\lambda_+]$, we choose the recovery window $[p_a,p_b]$ so that, at every output time $t\in[0,T_{\max}]$, its domain of dependence at the initial time lies strictly within the exact exponential segment $[0,p_{\max}-6]$. This gives
\[
 p_a=\max(\lambda_+,0)T_{\max}+1,
 \qquad
 p_b=p_a+1,
 \qquad
 p_{\max}=p_b+\max(-\lambda_-,0)T_{\max}+8.
\]
The solution of the continuous equation then satisfies $w(T,p)=e^{-p}y(T)$ throughout the recovery window. Let $\mathcal W$ index the auxiliary grid points in $[p_a,p_b]$, with first point $p_0=\min_{\ell\in\mathcal W}p_\ell$. Using the shifted exponential weights $\omega_\ell=e^{-(p_\ell-p_0)}\in(0,1]$, we recover the finite-time augmented state by a least-squares fit over the window,
\begin{equation}
 y_{\mathrm{rec}}(T)
 =e^{p_0}
  \frac{\sum_{\ell\in\mathcal W} \omega_\ell w(T,p_\ell)}
       {\sum_{\ell\in\mathcal W} \omega_\ell^2}.
 \label{eq:recovery}
\end{equation}
When $\lambda_+>0$, increasing $T_{\max}$ shifts $p_0$ to the right. The factor $e^{p_0}$ in Eq.~\eqref{eq:recovery} amplifies numerical error, while the geometric weight of the recovery window in quantum readout decays as $e^{-2p_0}$ (Eq.~\eqref{eq:proj-prob}).

The real parts of the first $N$ components of $y_{\mathrm{rec}}(T)$ give the fluence recovered by Schrödingerization, $\psi_{\mathrm{Sch}}(T)=\operatorname{Re}\bigl([y_{\mathrm{rec}}(T)]_{1:N}\bigr)$. Applying the same dose map $R$ as in Section~\ref{sec:rte} gives the recovered dose
\[
 d_{\mathrm{Sch}}(T)=R\psi_{\mathrm{Sch}}(T).
\]
We check the imaginary part of the recovered physical components, the agreement of each pointwise estimate $e^{p_\ell}w(T,p_\ell)$ with $y_{\mathrm{rec}}(T)$, and preservation of the auxiliary scalar $\sigma$. The 3D runs use a relative tolerance of $10^{-3}$ (Appendix~\ref{app:schrodinger-discretization}).

\paragraph{Evolution time and recovery window.}
For the mid-to-high-energy case and the high-energy beamlets, we screen candidate runs using separate criteria for the finite-time relative $L_2$ error against steady state, $\varepsilon_T(T)$ from Eq.~\eqref{eq:solver-time-error}, and for the first grid point in the recovery window,
\begin{equation}
 \varepsilon_T(T)\le 4\times10^{-4},
 \qquad p_0(T_{\max})\le 20 .
 \label{eq:t-window}
\end{equation}
Using the classical matrix exponential, we select the earliest candidate time at which the finite-time criterion holds and continues to hold at all later samples, requiring at least one later sample. We tighten the spectral upper bound by weighted Gershgorin iterations (Appendix~\ref{app:schrodinger-discretization}) and construct a single recovery grid for both output times using the later time.

\subsection{Evaluation design}
\label{sec:metrics}

\subsubsection{CSDA--FP dose accuracy}
\label{sec:eval_physics}

\paragraph{Patient cohort and classical baseline.}
We evaluated all 1080 beamlets per patient in four abdominal and four thoracic cases from the DoseRAD2026 training set. For each beamlet, we compared the classical CSDA--FP steady-state solution and the official Hong PBA baseline (pyRadPlan 0.3.5, default settings\cite{hong1996pencil,doserad2026pba}) with the same Geant4 MC reference dose. Both methods yield absolute doses for $10^6$ primary protons. We set the dose to zero in voxels with $\mathrm{HU}\le-1000$. Appendix~\ref{app:patient-metrics} gives the PBA settings and body-contour sensitivity analysis.

\paragraph{Official evaluation metrics.}
We first assessed the CSDA--FP proton transport model using the official DoseRAD metrics\cite{doserad2026metrics}.
Let $d_i$ and $d_i^{\mathrm{MC}}$ denote the predicted and reference doses in voxel $i$, respectively. The global MC maximum is $d_{\max}^{\mathrm{MC}}=\max_i d_i^{\mathrm{MC}}$, and the high-dose region is $\mathcal V_{10}=\{i:d_i^{\mathrm{MC}}\ge 0.1d_{\max}^{\mathrm{MC}}\}$. The mean absolute error in this region, expressed as a percentage of the global MC maximum, is
\begin{equation}
 \mathrm{MAE}_{\mathrm{high}}(\%)
 =\frac{100}{|\mathcal V_{10}|d_{\max}^{\mathrm{MC}}}
  \sum_{i\in\mathcal V_{10}}|d_i-d_i^{\mathrm{MC}}|.
 \label{eq:mae-high}
\end{equation}
We also compared predicted and reference integral depth-dose (IDD) curves, $I_k$ and $I_k^{\mathrm{MC}}$. To obtain each curve, we summed the 3D dose along the head--foot direction, resampled it onto a beam-aligned square grid with 1~mm spacing spanning the full transverse CT diagonal, and summed laterally. With a fixed number $K$ of depth samples, the root mean square error normalized to the reference peak is
\begin{equation}
 \mathrm{RMSE}_{\mathrm{IDD}}(\%)
 =\frac{100}{\max_k I_k^{\mathrm{MC}}}
  \sqrt{\frac{1}{K}\sum_{k=1}^{K}(I_k-I_k^{\mathrm{MC}})^2}.
 \label{eq:idd-distance}
\end{equation}

\paragraph{Additional dose metrics.}
We defined the distal range $R_{80}$ as the first depth beyond the peak at which each IDD curve fell to 80\% of its own maximum, and the range shift as $\Delta R_{80}=R_{80}-R_{80}^{\mathrm{MC}}$. At the MC IDD peak and the pre-peak midpoint, we measured the full width at half maximum (FWHM) along $u$ and the head--foot axis, the fraction of the dose integral within a 30~mm radius that lay in the 15--30~mm annulus, and the predicted-to-MC ratio of annular dose integrals. Paired summaries included only beamlets evaluable by all three methods. We also checked for negative doses in $\mathcal V_{10}$ and over the full field. Appendix~\ref{app:patient-metrics} gives the sampling procedures and boundary rules.

For each patient, we summed the absolute doses of all 1080 beamlets with equal weights on the native CT grid. In voxels receiving at least 10\% of the peak summed MC dose, we evaluated $\mathrm{MAE}_{\mathrm{high}}$ and the 3D local 1\%/1~mm gamma pass rate\cite{low1998gamma,doserad2026metrics}. Following the official evaluator, we clipped the summed predicted dose at zero for gamma scoring\cite{doserad2026evaluator}. Appendix~\ref{app:patient-metrics} describes the PyMedPhys calculation\cite{biggs2022pymedphys}.

\paragraph{Summary statistics and stratified analysis.}
We report equally weighted patient means and pooled beamlet medians and 95th percentiles (P95). For $\mathrm{MAE}_{\mathrm{high}}$, $\mathrm{RMSE}_{\mathrm{IDD}}$, and $|\Delta R_{80}|$, the paired error reduction is $\Delta e=e_{\mathrm{Hong\,PBA}}-e_{\text{CSDA--FP}}$. We summarize $\Delta e$ and the fraction of beamlets with $\Delta e>0$ by site and by incident energy ($E_0<100$, $100\le E_0<150$, and $E_0\ge150$, with $E_0$ in MeV).

\subsubsection{3D solver validation}
\label{sec:eval_solver}

The full beam envelope typically contains on the order of $10^8$ unknowns per beamlet at $(2,3,2)$~mm spacing. To fit the 3D validation runs on one GPU, we used a baseline spacing of $(2,3,4)$~mm and cropped the transverse domain around the beam axis. We retained the full beam-envelope depth, the range step $\Delta r=1$~mm, all 49 directions, and the upstream air correction. Within each comparison, both solvers used the same $(L,b,R)$.

We selected 20 low-energy beamlets from one abdominal and one thoracic patient, one from each of ten $36^\circ$ gantry-angle sectors per patient, blinded to solver outcomes (Appendix~\ref{app:solver-config}). For one additional 110.5~MeV beamlet and four high-energy beamlets, we compared the baseline time with a longer time selected in advance using Eq.~\eqref{eq:t-window}.

For a representative 72.3~MeV beamlet, we refined the transverse grid within the same physical window and compared two auxiliary grid spacings on the finer spatial grid. To isolate truncation error, we enlarged the window at fixed spatial spacing and compared the 3D dose, near-axis dose, and IDD over the common region with the full-domain steady-state solution (Appendix~\ref{app:transverse-domain}). Table~\ref{tab:exp_design} gives the grid sizes and evolution parameters.

\begin{table}[!htbp]
\centering
\renewcommand{\tablename}{Table}
\caption[Experimental configurations for 3D Schrödingerization and transverse cropping]{%
Experimental configurations for 3D Schrödingerization validation and transverse cropping. Grid sizes and spacings follow the axis order $s,z,u$. Energies are in MeV, spacings in mm, and the number of unknowns $N$ in millions.
The first three rows cover 25 distinct beamlets from 1ABB006 and 1THB002. The remaining three reuse \texttt{1ABB006 B0\_R6\_L0}.
$^*$Pre-selected per beamlet via Eq.~\eqref{eq:t-window}.
$^\dagger$Paired with the $55\times5\times5$ run in the same physical window.
$^\ddagger$Five cross-sections compared against the $55\times19\times15$ full-beamlet reference with $N=44.55\times10^6$ unknowns.}
\label{tab:exp_design}
\par\smallskip
\linespread{1.0}\selectfont
\small
\setlength{\tabcolsep}{3.6pt}
\renewcommand{\arraystretch}{1.12}
\begin{adjustbox}{max width=\linewidth}
\begin{tabular}{@{}lccccccc@{}}
\toprule
 & & & \multicolumn{3}{c}{Spatial discretization} & \multicolumn{2}{c}{Auxiliary evolution} \\
\cmidrule(lr){4-6}\cmidrule(l){7-8}
Experiment group & Beamlets & $E_0$ & $N_s\times N_z\times N_u$ & $h_s,h_z,h_u$ & $N$ & $\Delta p$ & $T$ \\
\midrule
\multicolumn{8}{@{}l}{\textit{3D Schrödingerization benchmarks in a fixed $15\times20~\mathrm{mm}^2$ transverse window}} \\
\addlinespace[2pt]
Low-E cohort & 20 & 45.6--72.3 & $(46\text{--}98)\times5\times5$ & $(2,3,4)$ & 2.99--5.58 & 0.125 & 110 \\
Mid-high-E case & 1 & 110.5 & $79\times5\times5$ & $(2,3,4)$ & 10.16 & 0.125 & 110, 119$^*$ \\
High-E diagnostics & 4 & 133.4--180.5 & $(111\text{--}141)\times5\times5$ & $(2,3,4)$ & 24.35--31.27 & 0.125 & 110, 167/171/177$^*$ \\
In-window refinement$^\dagger$ & 1 & 72.3 & $55\times9\times9$ & $(2,1.67,2.22)$ & 12.66 & 0.125, 0.0625 & 110 \\
\midrule
\multicolumn{8}{@{}l}{\textit{Fixed-spacing transverse cropping and multi-time decay in windows from $27\times36$ to $51\times60~\mathrm{mm}^2$}} \\
\addlinespace[2pt]
Classical cropping & 1 & 72.3 & $55\times(9\times9\text{--}17\times15)^\ddagger$ & $(2,3,4)$ & 12.66--39.86 & --- & Steady \\
Multi-time decay & 1 & 72.3 & $55\times9\times9$ & $(2,3,4)$ & 12.66 & 0.125 & 55, 83, 110 \\
\bottomrule
\end{tabular}
\end{adjustbox}
\end{table}

Appendix~\ref{app:one-dimensional} reports the one-dimensional convergence tests.

\paragraph{Errors against two classical references.}
On the shared system $(L,b,R)$, let $d_\star=R\psi_\star$ denote the classical group-by-group steady-state dose. We independently computed the classical dose at the same auxiliary time, $d_{\mathrm{ODE}}(T)=R\psi_{\mathrm{ODE}}(T)$, by applying the augmented matrix exponential with a scaled Taylor algorithm\cite{almohy2011expm}. For this reference we scaled the source column by $1/\|g\|_1$ and used $\|g\|_1$ as the initial auxiliary scalar. The dose recovered by Schrödingerization is $d_{\mathrm{Sch}}(T)=R\psi_{\mathrm{Sch}}(T)$. On the transport grid, we define three dimensionless relative $L_2$ dose errors,
\begin{align}
 \varepsilon_{\mathrm{total}}(T)
 &=\frac{\|d_{\mathrm{Sch}}(T)-d_\star\|_2}{\|d_\star\|_2},
 \label{eq:total-error}\\
 \varepsilon_{\mathrm{Sch}}(T)
 &=\frac{\|d_{\mathrm{Sch}}(T)-d_{\mathrm{ODE}}(T)\|_2}{\|d_{\mathrm{ODE}}(T)\|_2},
 \label{eq:solver-sch-error}\\
 \varepsilon_T(T)
 &=\frac{\|d_{\mathrm{ODE}}(T)-d_\star\|_2}{\|d_\star\|_2},
 \label{eq:solver-time-error}
\end{align}
which measure the total error, the additional numerical error introduced by Schrödingerization, and the finite-time deviation from steady state, respectively.

\paragraph{In-window dose accuracy and grid comparison.}
For comparisons with MC in a cropped domain, we selected native CT voxels within the common window satisfying $d_i^{\mathrm{MC}}\ge0.1d_{\max}^{\mathrm{MC}}$. After trilinear interpolation, we computed the in-window $\mathrm{MAE}_{\mathrm{high}}$ using Eq.~\eqref{eq:mae-high}, retaining the global $d_{\max}^{\mathrm{MC}}$ for normalization. To compare coarse- and fine-grid classical steady-state solutions in the same physical window, we first averaged the fine-grid dose onto the coarse grid in each depth layer using transverse overlap areas as weights. We then computed the relative $L_2$ difference. Appendix~\ref{app:solver-config} details the interpolation at the boundaries.

\subsubsection{Runtimes and quantum resource estimates}
\label{sec:eval_resources}

\paragraph{Classical runtimes.}
We measured median per-beamlet runtime for CSDA--FP and Hong PBA on an AMD EPYC 9K65 CPU with two threads per beamlet, including preparation, solution, and postprocessing. For the cropped 3D cases, we compared the steady-state solve on two CPU threads with Schrödingerization simulated on one NVIDIA RTX PRO 5000 GPU with 72~GB of memory. Appendices~\ref{app:patient-metrics} and~\ref{app:solver-config} detail the timing protocols for the full-envelope and cropped runs, respectively.

\paragraph{Gate-level resources and quantum readout.}
With flat binary encoding of the $(N+1)$-dimensional source-augmented state and the $N_p$ auxiliary grid points, the minimum register sizes are
\[
 q_{\mathrm{sys}}=\lceil\log_2(N+1)\rceil,
 \qquad
 q_p=\lceil\log_2 N_p\rceil,
\]
where the counts cover state encoding alone. For the representative 72.3~MeV beamlet on the coarse grid, we compiled one first-order Lie product-formula step for the first positive-frequency mode ($k=1$), retaining all nonzero couplings and assuming all-to-all logical connectivity. We counted work qubits, controlled-NOT (CX) gates, and logical circuit depth. Appendix~\ref{app:register-resources} gives the compilation procedure and step-count bound. The ideal joint probability of projecting the auxiliary register onto the normalized window state with amplitudes proportional to $e^{-p_\ell}$ for $\ell\in\mathcal W$ and selecting the first $N$ physical components is
\begin{equation}
 P_{\mathrm{phys}}
 =G_{\mathcal W}\frac{\|\psi(T)\|_2^2}{\sigma^2},
 \qquad
 G_{\mathcal W}
 =\frac{\sum_{\ell\in\mathcal W}e^{-2p_\ell}}
       {\sum_\ell|\phi(p_\ell)|^2},
 \label{eq:proj-prob}
\end{equation}
where $G_{\mathcal W}$ is a geometric factor determined solely by the discrete initial profile and the position of the recovery window. We evaluated the probability using the actual discrete profile $\phi(p_\ell)$, the source scaling $\sigma$, and the reference state $\psi_{\mathrm{ODE}}(T)$.

\section{Results}
\label{sec:results}

\begin{table}[!bp]
\centering
\renewcommand{\tablename}{Table}
\caption{Dose accuracy relative to Geant4 MC and two-thread CPU runtime for the eight patients. The summed-dose columns give high-dose MAE and the 3D local 1\%/1~mm gamma pass rate (10\% dose cutoff) for each patient's equal-weight sum of 1,080 beamlets. Dose errors and pass rates are percentages. The overall rows give equally weighted patient means, pooled beamlet medians and 95th percentiles, and median runtimes. Changes relative to Hong PBA are expressed as relative differences for dose errors, percentage points for gamma pass rate, and a ratio for runtime. Geant4 took approximately 2--3~h per beamlet on one CPU core~\cite{xiao2026doserad}.}
\label{tab:rte_mc}
\linespread{1.0}\selectfont
\small
\setlength{\tabcolsep}{3.6pt}
\renewcommand{\arraystretch}{1.05}
\begin{adjustbox}{max width=\linewidth}
\begin{tabular}{@{}ll @{\hspace{8pt}} *{3}{S[table-format=1.2]} @{\hspace{8pt}} *{3}{S[table-format=1.2]} @{\hspace{8pt}} S[table-format=1.2] S[table-format=2.2] @{\hspace{8pt}} S[table-format=2.2]@{}}
\toprule
\multirow{2}{*}[-2pt]{Patient} & \multirow{2}{*}[-2pt]{Model} & \multicolumn{3}{c}{High-dose MAE $\downarrow$} & \multicolumn{3}{c}{IDD RMSE $\downarrow$} & \multicolumn{2}{c}{Summed dose} & {Median runtime} \\
\cmidrule(lr){3-5}\cmidrule(lr){6-8}\cmidrule(lr){9-10}
 & & {Mean} & {Median} & {P95} & {Mean} & {Median} & {P95} & {MAE $\downarrow$} & {3D gamma $\uparrow$} & {s/beamlet} \\
\midrule
\multicolumn{11}{@{}l}{\textit{Abdomen}\quad 4 patients, 4,320 beamlets} \\
\addlinespace[2pt]
\multirow{2}{*}{1ABB006} & Hong PBA  & 2.44 & 2.37 & 3.93 & 1.37 & 1.25 & 2.62 & 0.71 & 90.06 & 11.85 \\
                         & CSDA--FP & 1.85 & 1.57 & 3.71 & 0.78 & 0.70 & 1.99 & 0.73 & 98.22 & 41.04 \\
\addlinespace[3pt]
\multirow{2}{*}{1ABB011} & Hong PBA  & 2.18 & 1.98 & 3.58 & 1.20 & 1.08 & 2.47 & 0.47 & 92.77 & 8.02 \\
                         & CSDA--FP & 1.85 & 1.62 & 3.77 & 0.79 & 0.73 & 1.92 & 0.63 & 98.26 & 46.06 \\
\addlinespace[3pt]
\multirow{2}{*}{1ABB020} & Hong PBA  & 2.68 & 2.16 & 5.73 & 1.43 & 1.32 & 2.90 & 0.65 & 88.84 & 6.87 \\
                         & CSDA--FP & 1.92 & 1.75 & 3.83 & 0.85 & 0.77 & 1.87 & 0.68 & 97.70 & 47.61 \\
\addlinespace[3pt]
\multirow{2}{*}{1ABB021} & Hong PBA  & 3.82 & 2.93 & 8.55 & 2.57 & 1.53 & 6.94 & 1.20 & 82.82 & 8.06 \\
                         & CSDA--FP & 2.13 & 1.82 & 4.28 & 1.00 & 0.75 & 2.58 & 0.80 & 96.19 & 44.70 \\
\midrule
\multicolumn{11}{@{}l}{\textit{Thorax}\quad 4 patients, 4,320 beamlets} \\
\addlinespace[2pt]
\multirow{2}{*}{1THB002} & Hong PBA  & 4.14 & 3.91 & 7.58 & 1.76 & 1.64 & 3.28 & 1.24 & 79.18 & 10.31 \\
                         & CSDA--FP & 1.83 & 1.67 & 3.42 & 0.83 & 0.73 & 1.78 & 0.53 & 96.78 & 32.43 \\
\addlinespace[3pt]
\multirow{2}{*}{1THB008} & Hong PBA  & 2.85 & 2.48 & 5.63 & 1.27 & 1.21 & 2.43 & 0.85 & 83.01 & 10.39 \\
                         & CSDA--FP & 1.51 & 1.36 & 2.88 & 0.72 & 0.64 & 1.59 & 0.49 & 95.04 & 31.41 \\
\addlinespace[3pt]
\multirow{2}{*}{1THB011} & Hong PBA  & 2.94 & 2.53 & 5.65 & 1.26 & 1.22 & 2.17 & 0.96 & 84.48 & 12.14 \\
                         & CSDA--FP & 1.48 & 1.32 & 2.88 & 0.65 & 0.58 & 1.32 & 0.48 & 97.20 & 26.29 \\
\addlinespace[3pt]
\multirow{2}{*}{1THB016} & Hong PBA  & 3.99 & 3.70 & 7.48 & 1.48 & 1.40 & 2.84 & 1.29 & 82.04 & 7.02 \\
                         & CSDA--FP & 1.90 & 1.76 & 3.54 & 0.83 & 0.70 & 1.98 & 0.63 & 95.97 & 26.15 \\
\midrule
\multicolumn{11}{@{}l}{\textbf{Overall}\quad 8 patients, 8,640 beamlets} \\
\addlinespace[2pt]
 & Hong PBA  & 3.13 & 2.67 & 6.42 & 1.54 & 1.32 & 2.95 & 0.92 & 85.40 & 9.19 \\
 & CSDA--FP & {\textbf{1.81}} & {\textbf{1.60}} & {\textbf{3.66}} & {\textbf{0.81}} & {\textbf{0.70}} & {\textbf{1.91}} & {\textbf{0.62}} & {\textbf{96.92}} & 32.88 \\
\cmidrule{1-11}
\multicolumn{2}{@{}l}{\textit{Change}} & {\footnotesize\textbf{$-$42.2\%}} & {\footnotesize\textbf{$-$40.0\%}} & {\footnotesize\textbf{$-$43.0\%}} & {\footnotesize\textbf{$-$47.7\%}} & {\footnotesize\textbf{$-$46.9\%}} & {\footnotesize\textbf{$-$35.2\%}} & {\footnotesize\textbf{$-$32.5\%}} & {\footnotesize\textbf{$+$11.52~pp}} & {\footnotesize $3.6\times$} \\
\bottomrule
\end{tabular}
\end{adjustbox}
\end{table}

\subsection{CSDA--FP dose accuracy}
\label{sec:res_rte}
\label{sec:res_external}

\paragraph{Beamlet-level accuracy.}
For the 8,640 beamlets evaluated over their full beam envelopes, CSDA--FP gave lower mean high-dose MAE and IDD RMSE against Geant4 MC than Hong PBA in each of the eight patients (Table~\ref{tab:rte_mc}). With equal weight for each patient, high-dose MAE fell from 3.13\% to 1.81\% and IDD RMSE from 1.54\% to 0.81\%.

\begin{figure}[!htbp]
\centering
\includegraphics[width=\linewidth]{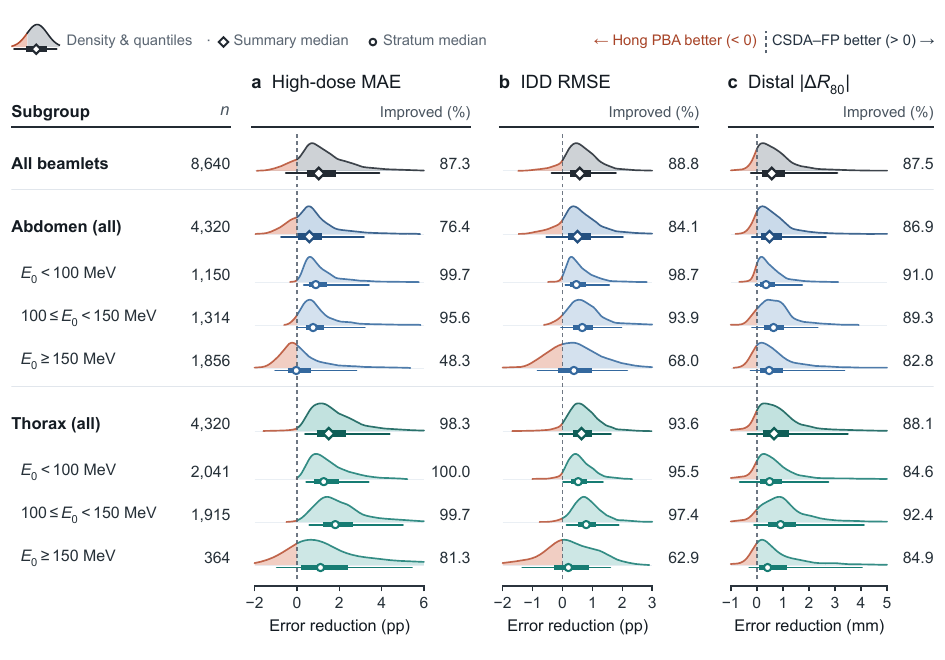}
\caption{Paired error reductions $\Delta e = e_{\mathrm{Hong\,PBA}} - e_{\text{CSDA--FP}}$ for beamlets from the eight DoseRAD2026 patients\cite{xiao2026doserad,xiao2026doserad_zenodo}, stratified by anatomical site and incident energy $E_0$. Panels a and b show reductions in high-dose MAE and IDD RMSE in percentage points. Panel c shows the reduction in absolute distal range shift in millimeters. Positive values favor CSDA--FP. Half-violins show kernel density estimates, open symbols mark medians, thick bars span P25--P75, and thin lines span P5--P95. The Improved column gives the fraction of beamlets with $\Delta e>0$.}
\label{fig:paired_distributions}
\end{figure}

The relative reduction in patient-averaged high-dose MAE declined with energy, from 56.0\% below 100~MeV to 22.7\% at or above 150~MeV. In the latter band, CSDA--FP reduced MAE in 81.3\% of thoracic beamlets and 48.3\% of abdominal beamlets (Fig.~\ref{fig:paired_distributions}). Beamlets in this energy band made up 43.0\% of the abdominal cohort and 8.4\% of the thoracic cohort.

Across all beamlets, the median absolute distal range shift relative to MC fell from 0.84~mm with Hong PBA to 0.19~mm with CSDA--FP. Even among high-energy abdominal beamlets, CSDA--FP reduced the absolute range shift in 82.8\% of cases.

At the MC IDD peak, CSDA--FP more than halved the median absolute beam-width error in both transverse directions relative to Hong PBA (Appendix Table~\ref{tab:native_profiles}). Both models underestimated peripheral dose. For beamlets at or above 150~MeV, the median fraction of the dose within a 30~mm radius falling in the 15--30~mm annulus at the MC peak was 9.89\% for MC, 5.33\% for Hong PBA, and 4.93\% for CSDA--FP. In the abdominal beamlet with the largest MAE increase relative to Hong PBA, CSDA--FP overestimated dose in the beam core despite a range shift of only $-0.02$~mm (Appendix Fig.~\ref{fig:cohort_tails}).

Across all 8,640 beamlets, CSDA--FP produced no negative dose in the MC high-dose regions. The ratio of integrated negative dose magnitude to integrated positive dose over the full field had a median of 0.004\%. The reductions in mean MAE and IDD RMSE persisted after excluding the nine beamlets affected by the Hong PBA body contour or all beamlets from the affected patient (Appendix~\ref{app:patient-metrics}).

\begin{figure}[!htbp]
\centering
\includegraphics[width=\linewidth]{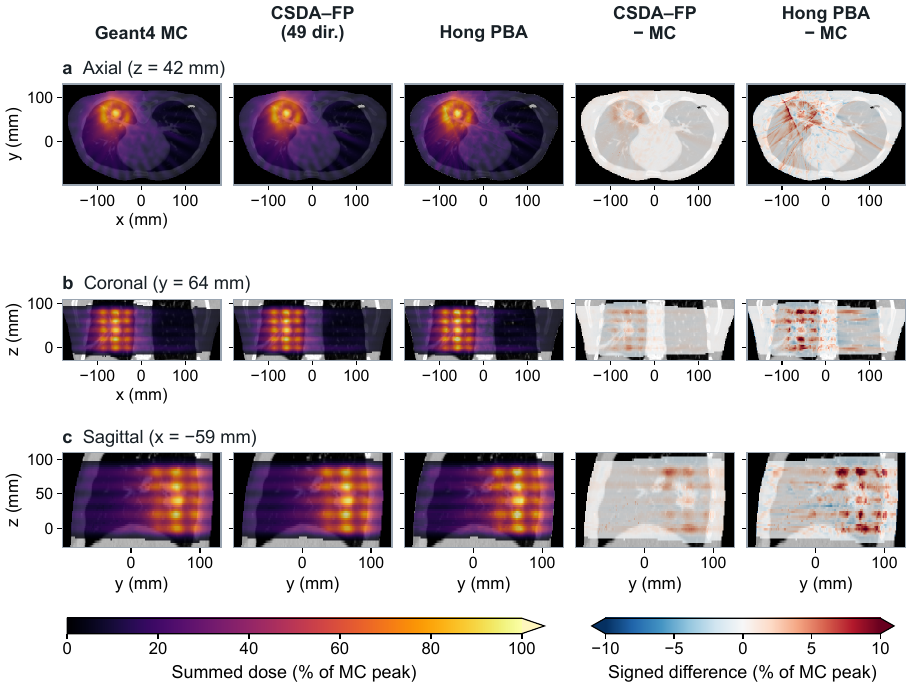}
\caption{Equal-weight sum of 1,080 beamlet doses for DoseRAD2026 thoracic case 1THB002 and dose differences relative to MC\cite{xiao2026doserad,thummerer2025synthrad}. Panels a, b, and c show the axial, coronal, and sagittal planes, respectively. The first three columns show the MC, CSDA--FP, and Hong PBA doses, normalized to the peak of the summed MC dose. Only doses $\ge2\%$ of that peak are shown in color. The last two columns show predicted dose minus MC dose, with red indicating overestimation and blue indicating underestimation.}
\label{fig:dose_sum1080}
\end{figure}

\paragraph{Patient-level summed dose.}
For the equal-weight sum of beamlet doses in each patient, mean high-dose MAE fell from 0.92\% with Hong PBA to 0.62\% with CSDA--FP, although MAE rose slightly in three abdominal cases (Table~\ref{tab:rte_mc}). The 3D local 1\%/1~mm gamma pass rate improved in every patient, rising from 85.40\% to 96.92\% on average. In thoracic case 1THB002, the radial streaks near lung--tissue interfaces in the Hong PBA dose difference from MC were much less pronounced with CSDA--FP (Fig.~\ref{fig:dose_sum1080}).

\subsection{3D Schrödingerization}
\label{sec:res_quantum}
\label{sec:res_3d}

\begin{figure}[!htbp]
\centering
\includegraphics[width=\linewidth]{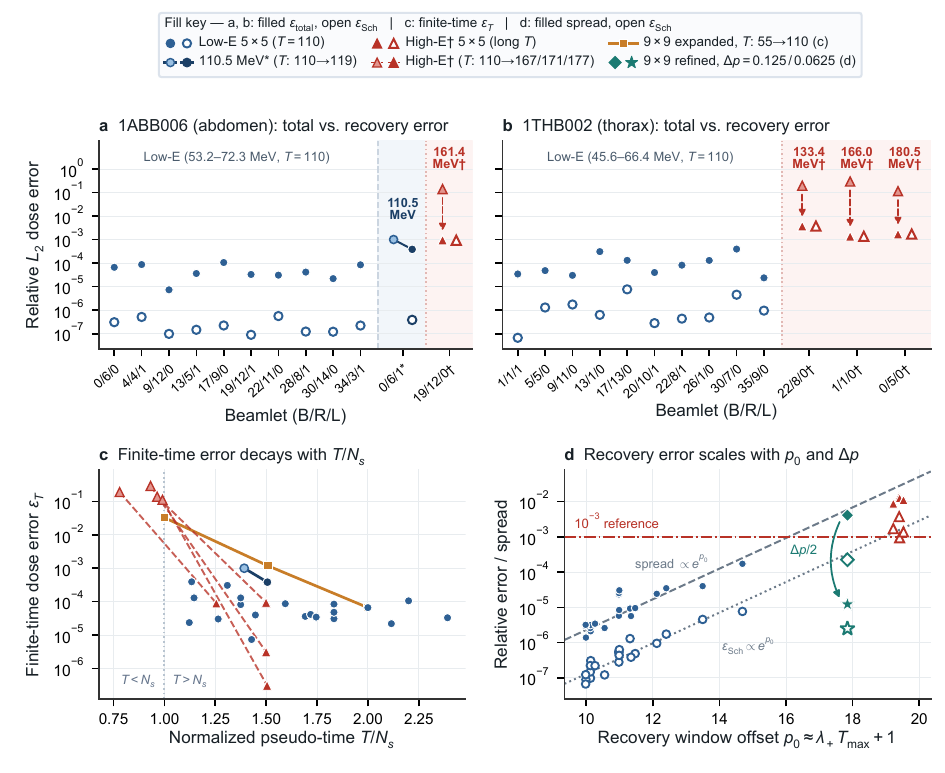}
\caption{Three-dimensional solver errors and recovery-window dispersion for DoseRAD2026 patient beamlets\cite{xiao2026doserad}. Panels a and b show total error $\varepsilon_{\mathrm{total}}$ and additional Schrödingerization error $\varepsilon_{\mathrm{Sch}}$ for beamlets from abdominal case 1ABB006 and thoracic case 1THB002. The asterisk marks the 110.5~MeV beamlet, and daggers mark high-energy beamlets that failed the window consistency check. Panel c shows how the finite-time error $\varepsilon_T$ decays with $T/N_s$. Lines connect output times for the same beamlet, and $9\times9$ denotes the enlarged window with fixed grid spacing. Panel d shows window dispersion and $\varepsilon_{\mathrm{Sch}}$ as functions of $p_0$ and $\Delta p$. All $5\times5$ cases used $\Delta p=0.125$. Gray lines show the $C e^{p_0}$ reference curves scaled to the medians, and the red line marks the $10^{-3}$ tolerance for window dispersion.}
\label{fig:solver-cohort20}
\end{figure}

\paragraph{Dose recovery at low energies.}
For the 20 low-energy beamlets shown in Appendix Fig.~\ref{fig:beamlet20_atlas}, the median relative $L_2$ error of the recovered 3D dose against the classical steady-state solution in the cropped window was $4.47\times10^{-5}$ (Table~\ref{tab:solver_comparison}). Against the classical solution at the same evolution time, the median error $\varepsilon_{\mathrm{Sch}}$ was $3.72\times10^{-7}$. Finite-time bias $\varepsilon_T$ dominated across the sampled anatomical paths, exceeding $\varepsilon_{\mathrm{Sch}}$ by a factor of 17--514 (Fig.~\ref{fig:solver-cohort20}).

\begin{table}[!b]
\centering
\renewcommand{\tablename}{Table}
\caption[3D Schrödingerized solver fidelity and in-window physical accuracy]{3D Schrödingerized solver fidelity and in-window physical accuracy for the validated runs and high-energy diagnostic runs specified in Table~\ref{tab:exp_design}. $^*$Both grids cover a fixed $110\times15\times20~\mathrm{mm}^3$ window. The refined $9\times9$ grid uses $\Delta p=0.0625$. $^\dagger$The diagnostic runs failed the $10^{-3}$ recovery criterion. Appendix Table~\ref{tab:highE_diagnostics} reports individual beamlet values and steady-state MAEs relative to MC.}
\label{tab:solver_comparison}
\par\smallskip
\linespread{1.0}\selectfont
\small
\setlength{\tabcolsep}{4.5pt}
\renewcommand{\arraystretch}{1.15}
\begin{adjustbox}{max width=\linewidth}
\begin{tabular}{@{}lcc@{\hspace{10pt}}ccc@{}}
\toprule
 & & Geant4 MC & \multicolumn{3}{c}{Relative $L_2$ dose error} \\
\cmidrule(l{4.5pt}r{10pt}){3-3}\cmidrule{4-6}
Case & $T$ & MAE, \% & $\varepsilon_{\mathrm{total}}$ & $\varepsilon_T$ & $\varepsilon_{\mathrm{Sch}}$ \\
\midrule
\multicolumn{6}{@{}l}{\textit{Runs meeting the internal $10^{-3}$ recovery criterion}} \\
\addlinespace[2pt]
Median across 20 low-energy beamlets & 110 & 2.20 & $4.47\times10^{-5}$ & $4.47\times10^{-5}$ & $3.72\times10^{-7}$ \\
\addlinespace[3pt]
\multirow{2}{*}{\texttt{1ABB006 B0\_R6\_L1}, 110.5~MeV} & 110 & 1.35 & $1.00\times10^{-3}$ & $1.00\times10^{-3}$ & $3.86\times10^{-7}$ \\
 & 119 & 1.35 & $3.83\times10^{-4}$ & $3.83\times10^{-4}$ & $3.85\times10^{-7}$ \\
\addlinespace[3pt]
\texttt{1ABB006 B0\_R6\_L0}, coarse $5\times5$$^*$ & 110 & 1.91 & $6.61\times10^{-5}$ & $6.62\times10^{-5}$ & $3.08\times10^{-7}$ \\
\texttt{1ABB006 B0\_R6\_L0}, refined $9\times9$$^*$ & 110 & 1.34 & $6.65\times10^{-5}$ & $6.60\times10^{-5}$ & $2.50\times10^{-6}$ \\
\midrule
\multicolumn{6}{@{}l}{\textit{Four high-energy diagnostic beamlets with $p_0=19.22\text{--}19.53$ at the later time}} \\
\addlinespace[2pt]
\multirow{2}{*}{Range across 133.4--180.5~MeV$^\dagger$} & 110 & 2.25--5.05 & $(1.13\text{--}2.92)\times10^{-1}$ & $(1.13\text{--}2.92)\times10^{-1}$ & $(1.47\text{--}3.92)\times10^{-3}$ \\
 & 167--177 & 1.85--5.14 & $(0.95\text{--}3.73)\times10^{-3}$ & $3.08\times10^{-7}\text{ to }9.43\times10^{-5}$ & $(0.94\text{--}3.73)\times10^{-3}$ \\
\bottomrule
\end{tabular}
\end{adjustbox}
\end{table}

\paragraph{Recovery limits at higher energies.}
Finite-time bias decreased with normalized evolution time $T/N_s$ (Fig.~\ref{fig:solver-cohort20}c). For the 110.5~MeV beamlet, extending evolution from $T=110$ to 119 reduced total error from $1.00\times10^{-3}$ to $3.83\times10^{-4}$, while $\varepsilon_{\mathrm{Sch}}$ remained below $4\times10^{-7}$ (Table~\ref{tab:solver_comparison}).

For all four high-energy beamlets (133.4--180.5~MeV), longer evolution reduced $\varepsilon_T$ below $10^{-4}$. With the spectral bounds used here, the recovery windows started at $p_0=19.22$--$19.53$ on the grids constructed for the later times. At $\Delta p=0.125$, all four beamlets failed the $10^{-3}$ window consistency check, and recovery error dominated at the later times (Appendix Table~\ref{tab:highE_diagnostics}). Across all 25 beamlets on $5\times5$ grids, both window dispersion and $\varepsilon_{\mathrm{Sch}}$ increased approximately as $e^{p_0}$, consistent with Eq.~\eqref{eq:recovery} (Fig.~\ref{fig:solver-cohort20}d).

\paragraph{Fixed-window grid refinement.}
\label{sec:res_grid}
For the representative 72.3~MeV abdominal beamlet, refining the transverse grid from $5\times5$ to $9\times9$ within a fixed window shifted the first recovery point to $p_0=17.85$. On the refined spatial grid, halving the auxiliary spacing from $\Delta p=0.125$ to 0.0625 reduced window dispersion from $4.11\times10^{-3}$ to $1.22\times10^{-5}$ and brought it below the recovery tolerance (Fig.~\ref{fig:solver-cohort20}d).

\begin{figure}[!htbp]
\centering
\includegraphics[width=\linewidth]{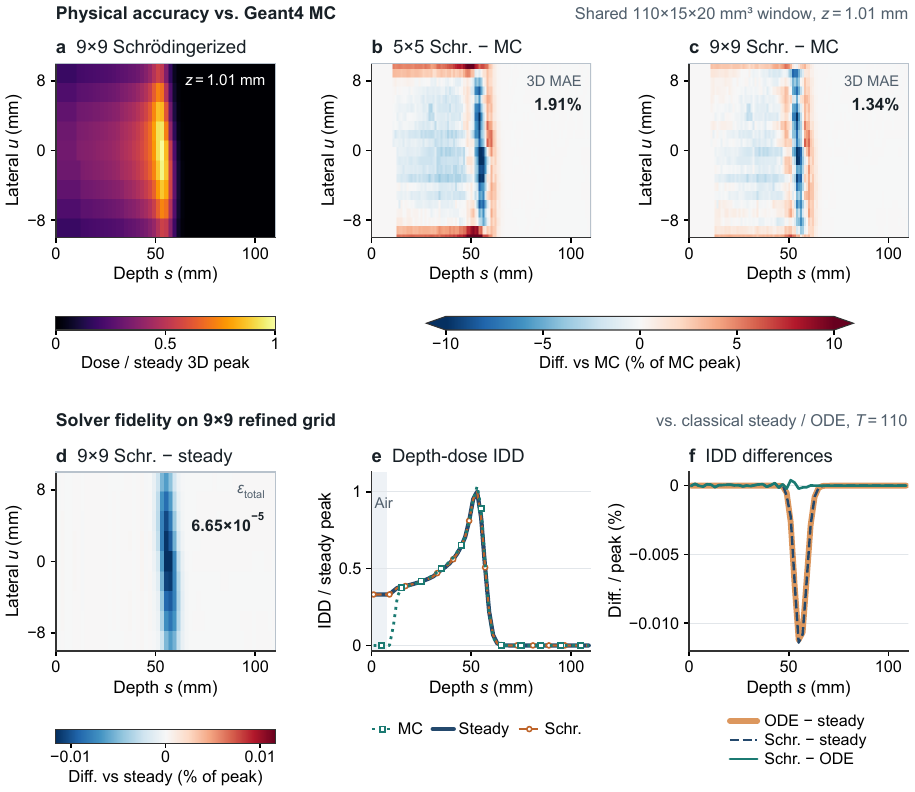}
\caption{Transverse grid refinement within a fixed window for the representative 72.3~MeV abdominal beamlet \texttt{1ABB006 B0\_R6\_L0}, evaluated against MC and the classical steady-state solution\cite{xiao2026doserad}. The fine grid uses $\Delta p=0.0625$. The top row shows physical accuracy in the central longitudinal plane shared by both grids. Panel a shows the recovered dose on the $9\times9$ fine grid. Panels b and c show recovered dose minus MC dose on the coarse and fine grids, respectively, normalized to the global MC peak. The annotations give the in-window 3D high-dose MAE. The bottom row shows solver fidelity on the fine grid. Panel d shows recovered dose minus classical steady-state dose in the same plane, on a color scale about three orders of magnitude finer than in the top row. Panel e shows IDD integrated over the common cross section. Panel f shows finite-time, total, and additional Schrödingerization deviations as functions of depth.}
\label{fig:quantum}
\end{figure}

Transverse refinement changed the classical steady-state 3D dose by 1.07\% in relative $L_2$ norm, more than two orders of magnitude above the total solver error of approximately $6.6\times10^{-5}$ on either grid. The recovered dose resolved this change and reproduced the reduction in high-dose MAE relative to MC, from 1.91\% to 1.34\% within the window (Fig.~\ref{fig:quantum}).

\paragraph{Transverse window truncation.}
At fixed grid spacing, cropping the domain changed the 3D dose of the same beamlet. Even in an enlarged $27\times36~\mathrm{mm}^2$ transverse window, the classical steady-state dose differed by 0.62\% in relative $L_2$ norm from the full-envelope reference over the common region. This difference was about 93 times the total Schrödingerization error in that window (Appendix Tables~\ref{tab:crop} and~\ref{tab:sch_scales}).

\subsection{Runtimes and quantum resource estimates}
\label{sec:res_cost}

\paragraph{Runtime comparison.}
Across the 20 low-energy beamlets, the structured steady-state solver took a median of 0.400~s on two CPU threads. Simulating Schrödingerization for the same operators took a median of 3.91~h on a single GPU. For the representative 72.3~MeV beamlet, refining both the transverse and auxiliary grids increased GPU runtime from 3.62 to 53.07~h (Table~\ref{tab:quantum_resources}).

\paragraph{Circuit costs and recovery probability.}
Flat binary encoding required 33--37 qubits for the system and auxiliary registers (Table~\ref{tab:quantum_resources}). For the 72.3~MeV coarse-grid beamlet, one first-order product-formula step for mode $k=1$ required 20 work qubits and $2.06\times10^8$ CX gates under the compilation assumptions of Section~\ref{sec:eval_resources}. The ideal joint probability of projecting onto the recovery window and the physical subspace was $P_{\mathrm{phys}}=3.60\times10^{-15}$ for this beamlet. As the recovery window shifted to larger $p_0$, its geometric factor $G_{\mathcal W}\propto e^{-2p_0}$ fell from $4.42\times10^{-12}$ in the coarse-grid case to $(2.99\text{--}5.48)\times10^{-20}$ in the four high-energy beamlets.

\begin{table}[!htbp]
\centering
\renewcommand{\tablename}{Table}
\caption[Classical solve times, quantum register capacities, and circuit/readout bottlenecks]{Classical steady-state runtimes on two CPU threads and Schrödingerization simulation times on one GPU for the representative 3D patient operators in Table~\ref{tab:exp_design}. The table also gives state-encoding register sizes, the recovery-window geometric factor $G_{\mathcal W}$, and single-mode gate and readout estimates. Section~\ref{sec:eval_resources} and Appendix~\ref{app:register-resources} give definitions and compilation details. $^\dagger$GPU times combine the two evolution times and exclude checkpoint I/O for restarted high-energy runs. The register count $q_{\mathrm{sys}}+q_p$ covers flat binary state encoding alone and excludes work, preparation, readout, and fault-tolerance overhead.}
\label{tab:quantum_resources}
\par\smallskip
\linespread{1.0}\selectfont
\small
\setlength{\tabcolsep}{3pt}
\renewcommand{\arraystretch}{1.12}
\begin{adjustbox}{max width=\linewidth}
\begin{tabular}{@{}lrrrrrr@{\hspace{8pt}}r@{}}
\toprule
 & & \multicolumn{2}{c}{Solve time} & & & & \\
\cmidrule(lr){3-4}
Configuration & $N/10^6$ & CPU, s & 1 GPU, h & $N_p$ & $q_{\mathrm{sys}}+q_p$ & $p_0$ & $G_{\mathcal W}$ \\
\midrule
\multicolumn{8}{@{}l}{\textit{Classical runtime, register capacity, and recovery-window geometric factor}} \\
\addlinespace[2pt]
72.3~MeV, $55\times5\times5$, $\Delta p=0.125$ & 3.91 & 0.350 & 3.62 & 2,048 & $22+11=33$ & 10.14 & $4.42\times10^{-12}$ \\
72.3~MeV, $55\times9\times9$, $\Delta p=0.0625$ & 12.66 & 1.178 & 53.07 & 4,320 & $24+13=37$ & 17.85 & $8.14\times10^{-19}$ \\
110.5~MeV, $79\times5\times5$, $\Delta p=0.125$ & 10.16 & 1.182 & $12.57^\dagger$ & 2,200 & $24+12=36$ & 11.35 & $3.82\times10^{-13}$ \\
133.4--180.5~MeV, $(111\text{--}141)\times5\times5$ & 24.35--31.27 & 2.812--4.152 & $61.11\text{--}71.35^\dagger$ & 3,125--3,267 & $25+12=37$ & 19.22--19.53 & $(2.99\text{--}5.48)\times10^{-20}$ \\
\midrule
\multicolumn{8}{@{}l}{\textit{Single-mode compilation and ideal readout for the 72.3~MeV beamlet on the $55\times5\times5$ grid at $k=1$}} \\
\addlinespace[2pt]
One 1st-order product-formula step & \multicolumn{7}{r}{22 state + 20 work qubits; $2.06\times10^8$ CX; logical depth $4.12\times10^8$} \\
Bound at $T=110$ and tolerance $0.01$ & \multicolumn{7}{r}{$1.06\times10^7$ steps; $2.18\times10^{15}$ CX} \\
Ideal joint projection probability & \multicolumn{7}{r}{$P_{\mathrm{phys}} = 3.60\times10^{-15}$ for the window state and physical subspace} \\
\bottomrule
\end{tabular}
\end{adjustbox}
\end{table}

\FloatBarrier
\section{Discussion}
\label{sec:discussion}

\subsection{Dose accuracy and bias}

At interfaces between tissues with markedly different properties, such as lung, bone, and soft tissue, protons that scatter away from the beam axis can enter a different material, altering their subsequent energy loss and range~\cite{schuemann2014site,taylor2017pencil}. The CSDA--FP proton transport model follows characteristics in 49 forward directions, coupling material-specific ranges to small-angle scattering on a common residual-range grid. This discretization improved predictions of lateral spread and range. In Figure~\ref{fig:dose_sum1080}, the streak artifacts seen with Hong PBA at tissue interfaces are much less pronounced with CSDA--FP.

The improvement in high-dose MAE was less consistent for high-energy abdominal beamlets (Fig.~\ref{fig:paired_distributions}). In three high-energy thoracic beamlets, the model overestimated dose in the beam core and underestimated it at the periphery. In one of these cases, widening the computational window or refining the angular grid had little effect on MAE (Appendix~\ref{app:residual-dose}). One possible source of this bias is the simplified treatment of secondary-particle transport. The model deposits a fixed fraction of the proton's remaining kinetic energy at the reaction site and omits transport of the secondary particles emitted at large angles that form the nuclear halo~\cite{gottschalk2015halo,durante2016nuclear}.

In three abdominal patients, CSDA--FP gave a slightly higher summed-dose MAE than Hong PBA despite a higher gamma pass rate (Table~\ref{tab:rte_mc}). Summed-dose MAE measures dose differences at fixed voxels, whereas the local gamma criterion allows for spatial displacement. Closer spatial agreement with MC can therefore coexist with residual bias in the beam core and periphery.

Appendix~\ref{app:external-models} compares CSDA--FP, Hong PBA, and PyDoseRT Proton\cite{zimmermann2026pydosert} against the same MC reference for two beamlets.

\subsection{Spectral bounds and solver error}

The classical matrix exponential solution at the same evolution time separates the finite-time bias $\varepsilon_T$ from the additional error $\varepsilon_{\mathrm{Sch}}$ introduced by Schrödingerization. Finite evolution time dominated the solver error in the low- and intermediate-energy cases (Table~\ref{tab:solver_comparison}). For the representative 72.3~MeV beamlet, the solver error was small enough to resolve the improvement in dose accuracy on the finer spatial grid (Fig.~\ref{fig:quantum}).

For the representative 72.3~MeV beamlet on the coarse grid, the numerical estimate of $\lambda_{\max}(H_1)$ was $3.61\times10^{-5}$, well below the Gershgorin upper bound of $0.0830$ used to place the recovery window. For each of the four high-energy beamlets, a positive Rayleigh quotient ($0.032$--$0.035$) established the presence of a positive eigenvalue in the symmetric part of the physical block before source augmentation. Extending $T$ reduced the finite-time bias below $10^{-4}$ for all four beamlets, but all four failed the window consistency check at $\Delta p=0.125$ (Appendix Table~\ref{tab:highE_diagnostics}). With the conservative spectral bounds used here, the window lay far enough along the auxiliary coordinate for the factor $e^{p_0}$ in Eq.~\eqref{eq:recovery} to amplify numerical errors. For the initial profile used here, the same shift reduced the geometric projection weight as $e^{-2p_0}$ (Table~\ref{tab:quantum_resources}).

Halving $\Delta p$ reduced window dispersion by more than two orders of magnitude in scalar tests using the high-energy spectral bounds (Appendix~\ref{app:solver-config}). Refining the auxiliary grid can thus improve numerical recovery while leaving the exponential dependence of the projection weight on window position intact.

\subsection{Prospects for quantum advantage}
\label{sec:disc_algorithms}

In our forward scheme, protons stay in the same energy group or move to a lower one as transport advances through successive depth layers. The resulting block lower triangular structure of $L$ permits a single forward substitution sweep, which took at most a few seconds on two CPU threads for the cropped cases in Table~\ref{tab:quantum_resources}. Even with only 33--37 qubits for state encoding, a single product-formula step for one mode of the representative coarse-grid beamlet required more than $2\times10^8$ CX gates. Implementing the full evolution would also require control over the auxiliary frequency modes.

For the same beamlet, the ideal joint projection probability of $P_{\mathrm{phys}}=3.60\times10^{-15}$ implies that even amplitude amplification would require on the order of $10^7$ coherent iterations~\cite{brassard2002amplitude}. An independent estimate assuming direct sampling from the dose distribution required millions of samples for a 1\% high-dose MAE in 3D (Appendix~\ref{app:reconstruction-readout}). These costs make it difficult for a quantum solver to outperform classical forward substitution when calculating voxelwise 3D dose for a single beamlet~\cite{aaronson2015fineprint,montanaro2016fem}.

For one beamlet, the 26-direction upwind scheme had a smaller spectral upper bound than the 49-direction scheme on the same full central-axis grid (Appendix~\ref{app:solver-config}). Yet at the peak depth in water, the 26-direction scheme overestimated the fraction of dose in the central cell by 55\% (Appendix~\ref{app:water-validation}). The schemes differ in angular coverage and spatial discretization, so this comparison cannot isolate the contribution of negative higher-order weights to the largest eigenvalue.

Coupled transport problems with large-angle backscattering and secondary particles offer a setting in which the classical forward sweep no longer applies. A dissipative reformulation could permit a linear combination of Hamiltonian simulations\cite{an2023lchs}, for which a faster-decaying kernel reduces query costs at high precision\cite{an2026nearoptimal}. Compact block encodings that exploit local transport stencils could reduce the cost of evolving each mode~\cite{low2019qubitization}. Scalar dose functionals $c^\top d=(R^\top c)^\top\psi$ for targets or organs at risk could also be estimated without reconstructing each voxel. If the normalized fluence and weight states can be prepared efficiently and their norms are known, amplitude estimation gives their overlap to a specified additive precision~\cite{brassard2002amplitude,montanaro2016fem}.

\subsection{Study limitations}

For the eight DoseRAD2026 training cases analyzed here~\cite{xiao2026doserad}, we had neither clinical inverse-planning weights nor target and organ-at-risk contours registered to the dose CT. Our patient-level analysis therefore covered equal-weight beamlet sums. The available data precluded evaluation of inverse-planned treatments and dose--volume histograms.

The 49-direction Schrödingerization calculations for the 25 patient beamlets used cropped transverse windows. For the representative beamlet, the truncation error in an enlarged window still exceeded the solver error (Appendix Tables~\ref{tab:crop} and~\ref{tab:sch_scales}). Agreement with a reference solution inside the window therefore does not establish physical accuracy across the full beam envelope. We did not repeat the high-energy 3D calculations with all modes at the finer auxiliary spacing or with tighter spectral bounds.

All 3D Schrödingerization results came from simulations on a classical GPU. Single-mode circuit compilation assumed all-to-all connectivity among logical qubits and excluded hardware noise, routing, and fault-tolerance overhead.

\subsection{Conclusion}
\label{sec:conclusion}

Across eight patients, CSDA--FP predicted beamlet dose and range more accurately than Hong PBA in heterogeneous anatomy. In GPU simulations, Schrödingerization reproduced the classical steady-state dose for low- and intermediate-energy beamlets in cropped windows. The four high-energy cases exposed a limit to extending the evolution toward steady state. For the spectral bounds and initial profile used here, moving the recovery window to larger auxiliary-coordinate values both amplified numerical recovery error and reduced the quantum projection weight of the window.

\section*{Acknowledgements}
This work is supported by Shanghai UnitaryLab Quantum Technology Co., Ltd.

\section*{Conflict of interest}
The authors declare no potential conflicts of interest related to this work.

\bibliographystyle{unsrtnat_short}
\bibliography{references}

\appendix
\section{Numerical validation and implementation}
\label{app:numerical-validation}

\subsection{CSDA--FP discretization and dose mapping}
\label{app:transport-discretization}

\paragraph{Material classes and entrance source.}
We determined cell densities using the HU--density calibration in the DoseRAD2026 beam parameter file\cite{xiao2026doserad_zenodo}. The elemental mass fractions for the 86 tissue classes came from \texttt{DICOMphantom.cc} in the DoseRAD2026 simulation code\cite{doserad2026materials}. We precomputed the mass stopping power and mass radiation length for each material with Geant4\cite{agostinelli2003geant4} and assigned the material class from the mean HU in each cell.
Each material interval includes its lower endpoint and excludes its upper endpoint. The boundaries from $-1024$ to $120$~HU are $-1024,-950,-90,-64,-38,\allowbreak-24,-10,4,18,70,120$, followed by intervals of 20~HU up to $1620$~HU. We assigned values below $-1024$~HU to the lowest class, values in $[1620,3000)$~HU to the $[1600,1620)$~HU bone class, and values with $\mathrm{HU}\ge3000$ to a high-density terminal class with the same elemental composition as bone in that interval. To tabulate the mass range for each material, we integrated the reciprocal mass stopping power between energy nodes by the trapezoidal rule. Below the first node we used the stopping power at that node. We used piecewise linear interpolation to convert between range and energy.

We sampled and normalized the Gaussian energy spectrum at 4001 equally spaced points over $E_0\pm4\sigma_E$. After subtracting the energy lost in upstream air at each point, we distributed its weight linearly between adjacent energy groups according to residual range. This gave the incident fraction $f_j$ in group $j$. After correcting for spot broadening in air as described in Section~\ref{sec:rte}, we multiplied the Gaussian interval probabilities along the two transverse axes to obtain the probability $p_c$ that a proton in the spot enters through cell face $c$. The entrance source in the beam-axis direction is $b_{jcm}=10^6 f_jp_c/(h_uh_zh_s)$, with cell dimensions in cm. We discarded the fraction of the spot outside the window and set the source to zero at all other positions and directions.

\paragraph{Discrete weights for range straggling.}
We used Bortfeld's empirical relation for range straggling in water\cite{bortfeld1997analytical}. Assuming that the variance increments along successive path segments are additive\cite{vanstalle2018analytical}, we used the same expression for the target variance in every material, $v=[\sigma_R^2(r_j)-\sigma_R^2(r_{\mathrm{out}})]/\Delta r^2$. If $r_{\mathrm{out}}=0$, all weight goes to the stopped state. Otherwise, let $x=r_{\mathrm{out}}/\Delta r$, $q=\lfloor x\rfloor$, $\theta=x-q$, $n=\lfloor x+1/2\rfloor$, and $d=x-n$. For incident group $j$, we calculate the weights as follows.
\begin{itemize}
 \item If $v\le\theta(1-\theta)$, or if both $v\le1/2$ and $n+1>j$, we use adjacent nodes $q,q+1$ with weights $1-\theta,\theta$, respectively. The resulting variance is $\theta(1-\theta)$.
 \item If $\theta(1-\theta)<v\le1/2$ and $n+1\le j$, we match the mean and variance on nodes $n-1,n,n+1$. The respective weights are
 \begin{equation}
  \frac{v+d^2-d}{2},\qquad 1-v-d^2,\qquad \frac{v+d^2+d}{2}.
  \label{eq:three-point-stencil}
 \end{equation}
 \item If $v>1/2$, we use discrete Gaussian weights $\hat w_k\propto\exp[-(k-x)^2/(2v)]$. For each incident group we set $K=\lceil5\sqrt{v_{\max}}\rceil+1$, where $v_{\max}$ is the largest variance among the states in that group that use the Gaussian stencil. We normalize the weights over $q-K\le k\le\min(q+K+1,j)$.
\end{itemize}
For each stencil, we combine the contributions with $k\le0$ into the stopped-state weight $w_0$ and denote the remaining weights by $w_k$. Combining weights in the stopped state or truncating the high-energy tail changes the moments of the discrete distribution.

\paragraph{Energy deposited per proton.}
We used the Bortfeld model described in the main text\cite{bortfeld1997analytical} for the surviving fraction of primary protons $P$ and the locally deposited fraction of nuclear reaction energy $\gamma=0.6$. We used the weights before attenuation to calculate the mean exit energy $\bar E=\sum_{k=1}^jw_kE_k$ and approximated the energy at the reaction by $E_{\mathrm{mid}}=(E_j+\bar E)/2$. The deposited and escaping energies per proton entering the cell, both expressed in MeV, are
\begin{equation}
 \epsilon^{\mathrm{dep}}_{jcm}=\tfrac{1+P}{2}(E_j-\bar E)+\gamma(1-P)E_{\mathrm{mid}},
 \qquad
 \epsilon^{\mathrm{esc}}_{jcm}=(1-\gamma)(1-P)E_{\mathrm{mid}}.
 \label{eq:char-edep}
\end{equation}
Only $\epsilon^{\mathrm{dep}}_{jcm}$ contributes to Eq.~\eqref{eq:dose}. The surviving primary protons carry $P\bar E$ downstream, and the three terms sum to $E_j$.

\paragraph{Groupwise solution.}
After ordering the groups by decreasing energy, group $j$ satisfies $B_j\psi_j=b_j+\sum_{k>j}K_{j,k}\psi_k$, where $B_j$ contains the within-group spatial coupling and $K_{j,k}$ is the transfer block from group $k$ to group $j$. The 49-direction scheme proceeds one depth layer at a time, solving the angular block $M_{cj}=\operatorname{diag}(a_m)-\kappa_{cj}Q$ within each cell. Its four-point transverse interpolation uses offsets $-1,0,1,2$ along each axis, measured in the direction of displacement, and adds the corrections from the two axes. The 26-direction six-face upwind scheme used for comparison sets $a_m=\sum_{\alpha\in\{s,z,u\}}|\Omega_{m,\alpha}|/h_\alpha$ and uses the same effective path length $\ell_m=1/a_m$ for all outflow faces. We solved its within-group systems using GMRES\cite{saad1986gmres} with the cellwise $M_{cj}^{-1}$ as the preconditioner.

\paragraph{Convergence of the 49-direction scheme.}
After reordering Eq.~\eqref{eq:pseudo} by depth, we write $D_L^{1/2}AD_L^{-1/2}=-S+F$. The matrix $S$ is block diagonal with blocks $D_{cj}^{-1/2}M_{cj}D_{cj}^{-1/2}$, where $D_{cj}=\operatorname{diag}(M_{cj})$. For each angular coordinate, the fourth-order difference operator with reflecting boundaries can be written as $(U-U^2/12)/\Delta\theta^2$, where $U$ is the dimensionless, symmetric negative semidefinite three-point second-difference matrix. Thus $-Q\succeq0$, which, together with $a_m>0$, gives $\mu=\lambda_{\min}(S)>0$. The matrix $F$ transfers fluence only from one depth layer to the next. Let $\nu=\|F\|_2$. In the variation-of-constants expansion of the matrix exponential, the term containing $k$ factors of $F$ has norm at most $e^{-\mu T}(\nu T)^k/k!$. For $k\ge N_s$, this term vanishes because propagation extends beyond the final layer. With $\|x\|_{D_L}=\|D_L^{1/2}x\|_2$, we obtain
\begin{equation}
 \|\psi(T)-\psi_\star\|_{D_L}
 \le e^{-\mu T}\sum_{k=0}^{N_s-1}\frac{(\nu T)^k}{k!}
       \|\psi(0)-\psi_\star\|_{D_L}.
 \label{eq:forward-decay}
\end{equation}
This bound applies only to the 49-direction scheme with forward propagation from layer to layer.

\subsection{Transport validation in homogeneous water}
\label{app:water-validation}

For longitudinal validation, we tested incident energies of 72.33, 83.13, 150.35, and 200.80~MeV. At each energy, we used depth steps of $h_s=0.5$ and 1~mm and set the residual-range spacing to $\Delta r=h_s/4$. The reference calculation used the same water stopping-power table, incident energy spectrum, and Bortfeld-type parameters for range broadening and nuclear attenuation as the characteristic scheme\cite{bortfeld1997analytical}. It independently integrated the initial range distribution and the dose deposited in each depth cell by numerical quadrature. At all four energies and both depth steps, the absolute difference in distal $R_{80}$ between the characteristic solution and the quadrature reference was below 0.032~mm.

For the lateral reference, we used the Fermi--Eyges projected second spatial moment in Eq.~(4) of Kanematsu\cite{kanematsu2008alternative} to add the contribution from scattering in water to the incident spot variance. The reference and the CSDA--FP model used the same scattering power. We integrated the Gaussian profile over the central cell to obtain the reference central-cell dose fraction and normalized the numerical profile by the total dose in the depth layer. For two-dimensional line beams at 104.17, 148.72, and 200.80~MeV, we compared the 26- and 7-direction discretizations and included the cell-width correction $h_u^2/12$ in the reference variance. For a three-dimensional pencil beam at 148.72~MeV, we compared the 26- and 49-direction discretizations and used the standard deviation of the continuous Gaussian distribution as the reference width. Both tests used a spatial step of 2~mm and $\Delta r=0.5$~mm. At the three-dimensional pencil beam's peak depth of 155~mm, the reference width was 5.98~mm. The 26- and 49-direction discretizations gave root mean square widths of 4.83 and 5.91~mm and central-cell dose fractions of 1.55 and 1.03 times the reference fraction, respectively.

\subsection{Patient dose evaluation}
\label{app:patient-metrics}

\paragraph{Baseline and scoring.}
We ran the DoseRAD2026 Hong PBA (\texttt{6330b63}) with pyRadPlan 0.3.5\cite{hong1996pencil,doserad2026pba}. The NumPy backend ran on the CPU with the \texttt{Generic} machine model, nearest-energy matching, air-offset correction, and a 25~mm lateral cutoff. The source and target coordinates in the DoseRAD plan were 1000~mm apart. Hong PBA reconstructed the source from the planned target and gantry angle using the machine model's 10\,000~mm virtual source distance. The default body contour retained the largest connected component after thresholding at $-200$~HU. We mapped the CSDA--FP dose to the same native CT grid by trilinear interpolation. We evaluated Eqs.~\eqref{eq:mae-high} and~\eqref{eq:idd-distance} using commit \texttt{fcb42a5} of the official DoseRAD2026 evaluator\cite{doserad2026evaluator}. For IDD resampling, we used linear interpolation with zero padding outside the image and retained the depth grid spanning the full transverse CT diagonal. To calculate $\Delta R_{80}$, we located the first downward crossing after the peak by linear interpolation between adjacent samples. We omitted the range difference for any beamlet without a crossing.

\paragraph{Lateral profiles and peripheral dose.}
We evaluated all three dose distributions at the MC IDD peak and at the pre-peak midpoint, halfway between the depth where the MC IDD first reached 10\% of its peak and the peak depth. Along the $u$ and head--foot axes, we sampled the profiles over $[-40,40]$~mm relative to the planned beam axis, using trilinear interpolation at 0.5~mm intervals. We defined the beam width as the width of the contiguous interval at or above half maximum that contained the global peak. We interpolated both endpoints linearly and required a positive peak and a crossing on each side. We integrated signed dose over the annulus and disk on a square grid with 1~mm spacing, requiring the entire disk to lie within the image and the denominator of the ratio to be positive. Table~\ref{tab:native_profiles} gives the number of beamlets evaluable by all three methods for each metric. The ratio of the predicted to the MC dose integral over the annulus was evaluable for 8640 beamlets at the peak and 8627 at the pre-peak midpoint.

\begin{table}[!htbp]
\centering
\caption{Beam width and peripheral dose at matched physical depths for the cohort of 8640 beamlets from eight patients. For each metric, $n$ is the number of beamlets evaluable by all three methods. The peripheral dose fraction is the integrated dose in the 15--30~mm annulus expressed as a percentage of the dose integral in the disk of radius 30~mm. Widths are in millimeters. The last two columns give the median of the per-beamlet absolute differences from MC, expressed in millimeters for widths and percentage points for peripheral dose fractions.}
\label{tab:native_profiles}
\small\setlength{\tabcolsep}{4pt}
\begin{adjustbox}{max width=\linewidth}
\begin{tabular}{@{}llrrrrrr@{}}
\toprule
& & & \multicolumn{3}{c}{Median across beamlets} & \multicolumn{2}{c}{Median absolute difference} \\
\cmidrule(lr){4-6}\cmidrule(l){7-8}
Depth & Metric & $n$ & MC & Hong PBA & CSDA--FP & Hong PBA & CSDA--FP \\
\midrule
Pre-peak midpoint & $u$-axis FWHM & 8607 & 14.30 & 14.68 & 14.45 & 0.41 & 0.17 \\
 & Head--foot FWHM & 8575 & 14.71 & 14.94 & 14.66 & 0.28 & 0.11 \\
 & Peripheral fraction & 8613 & 8.15 & 6.12 & 5.80 & 2.42 & 2.38 \\
\addlinespace[2pt]
MC peak plane & $u$-axis FWHM & 8631 & 14.71 & 14.24 & 14.67 & 0.89 & 0.29 \\
 & Head--foot FWHM & 8631 & 15.67 & 15.48 & 15.32 & 0.76 & 0.36 \\
 & Peripheral fraction & 8631 & 11.12 & 6.98 & 7.75 & 3.28 & 3.05 \\
\bottomrule
\end{tabular}
\end{adjustbox}
\end{table}

\paragraph{Dose summation and blockwise gamma scoring.}
For each patient, we summed the beamlet doses voxel by voxel in double precision. For the summed dose, we used the gamma criteria from the official evaluator\cite{doserad2026evaluator} and computed the 3D local gamma pass rate\cite{low1998gamma} in spatial blocks with PyMedPhys 0.41.0\cite{biggs2022pymedphys}, using trilinear interpolation with \texttt{interp\_fraction=10}. Section~\ref{sec:eval_physics} gives the dose-difference and distance-to-agreement criteria. We processed three CT slices at a time. For each block, we extended the predicted dose by two slices totaling 6~mm at each end along the head--foot axis and by 3~mm on each side in the transverse plane. These margins covered the 1~mm search radius and the neighboring interpolation points. We set the upper limit of the gamma search to 1.0001 and stopped searching a voxel as soon as it met the passing criterion of $\gamma\le1$. For every patient, the voxels with finite gamma values coincided with those receiving at least 10\% of the patient's peak summed MC dose, for a total of 5\,817\,036 voxels. Doses were nonnegative throughout the high-dose region and its 1~mm search neighborhood, so clipping the predicted dose at zero had no effect there.

\paragraph{Per-beamlet timing.}
In the main eight-patient evaluation, we ran four independent beamlet processes concurrently, with two threads per process and no cache sharing between beamlets. Per-beamlet runtime included model setup, solution, and postprocessing. We recorded the time spent reading the MC dose, scoring, and writing to disk separately. For beamlets reused from case 1THB002, we retained the timings from the original runs.

\begin{figure}[!htbp]
\centering
\includegraphics[width=\linewidth]{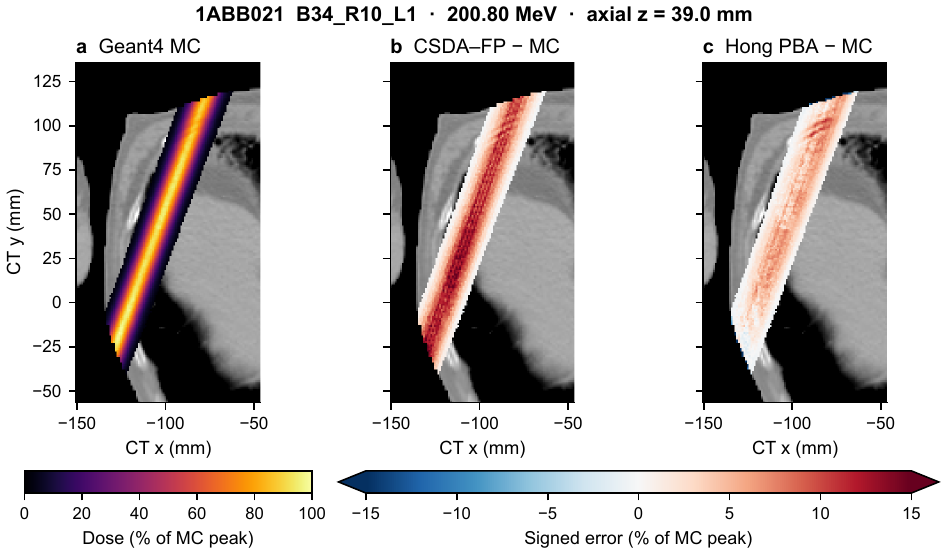}\par
\smallskip
\includegraphics[width=\linewidth]{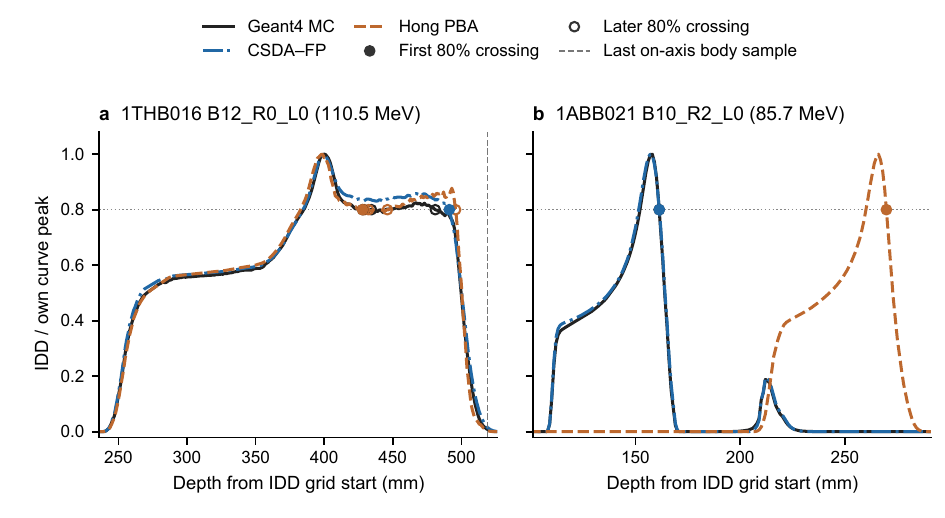}
\caption{Beamlets with extreme errors among the eight DoseRAD2026 patients\cite{xiao2026doserad,thummerer2025synthrad}. The top row shows beamlet \texttt{1ABB021 B34\_R10\_L1}, for which CSDA--FP MAE exceeded Hong PBA MAE by the largest margin. The axial slice at $z=39.0$~mm has the largest sum of MC voxel doses. Shading marks voxels receiving at least 2\% of the global MC peak dose. The bottom row shows the IDD curves for the beamlet with the largest $|\Delta R_{80}|$ for each method. Each curve is normalized to its own peak. Filled and open markers indicate the first and subsequent downward 80\% crossings, respectively. The vertical dashed line marks the last sample on the central ray with $\mathrm{HU}>-1000$. In the lower-right panel, this sample lies beyond the plotted range at a depth of 485~mm. Depth is measured from the origin of the official IDD grid.}
\label{fig:cohort_tails}
\end{figure}

\paragraph{Range crossings and body contour sensitivity.}
All 25\,920 IDD curves from the eight patients had a downward 80\% crossing after the peak. For 136 beamlets, at least one curve had multiple crossings. For 666 beamlets, the MC crossing lay within 2~mm of the last point on the central ray with $\mathrm{HU}>-1000$. Two beamlets belonged to both groups. Among the remaining 7840 beamlets, median $|\Delta R_{80}|$ was 0.875~mm for Hong PBA and 0.210~mm for the CSDA--FP model, with P95 values of 3.86 and 1.53~mm, respectively. Figure~\ref{fig:cohort_tails} shows the IDD curves for \texttt{1THB016 B12\_R0\_L0}. The MC and CSDA--FP peak positions differed by only 1~mm, but $\Delta R_{80}$ was $+63.17$~mm at the first downward crossing and $+10.22$~mm at the last.

For nine beamlets in case 1ABB021, Hong PBA gave zero dose in the MC peak plane. For each beamlet, we identified the CT voxel nearest the intersection of the planned beam axis with that plane. All nine voxels lay in the second-largest connected component, which the default body contour excluded. Retaining the two largest components restored nonzero doses for all nine beamlets. For example, the MAE for \texttt{B10\_R2\_L0} fell from 24.97\% to 5.00\%, and $\Delta R_{80}$ changed from $+108.48$ to $-2.31$~mm. Whether we excluded these nine beamlets or the entire case 1ABB021, the CSDA--FP model reduced the equally weighted mean of patient MAEs by 41.8\% relative to Hong PBA. The corresponding IDD error reductions were 46.9\% and 44.2\%, respectively.

\subsection{Two-beamlet comparison with PyDoseRT Proton}
\label{app:external-models}

We ran FP32 inference on the CPU with PyDoseRT Proton\cite{zimmermann2026pydosert}. We used the exponential moving average weights from epoch 27 in the CT checkpoint released by the authors at \href{https://github.com/LFetty/doserad2026-maalgo/tree/f6c148f1c02327f07a90f8879b99911100fc5e82/model_ct}{commit \texttt{f6c148f}}. All three methods in Table~\ref{tab:pydosert_local} used the same CT, plan, MC reference dose, and beam-aligned IDD evaluator. Both beamlets came from case 1THB002, which the authors used for model selection. This comparison serves only to check dose predictions for these two beamlets.

\begin{table}[!htbp]
\centering
\caption{Dose errors relative to Geant4 MC for two selected beamlets from patient 1THB002. Errors are expressed as percentages. The CSDA--FP model used 49 discrete directions. Boldface indicates the lowest value for each metric within each beamlet.}
\label{tab:pydosert_local}
\small\setlength{\tabcolsep}{5pt}\renewcommand{\arraystretch}{1.15}
\begin{adjustbox}{max width=\linewidth}
\begin{tabular}{lrrrrrr}
\toprule
& \multicolumn{2}{c}{Hong PBA} & \multicolumn{2}{c}{CSDA--FP} & \multicolumn{2}{c}{PyDoseRT} \\
\cmidrule(lr){2-3}\cmidrule(lr){4-5}\cmidrule(lr){6-7}
Beamlet & MAE & IDD & MAE & IDD & MAE & IDD \\
\midrule
B0\_R6\_L0 & 4.529 & 2.134 & 1.761 & \textbf{0.680} & \textbf{0.571} & 0.890 \\
B10\_R1\_L0 & 4.650 & 1.688 & 1.973 & 0.469 & \textbf{1.073} & \textbf{0.398} \\
\bottomrule
\end{tabular}
\end{adjustbox}
\end{table}

\subsection{Sensitivity to longitudinal domain boundaries}
\label{app:longitudinal-domain}
\label{sec:res_domain}

The beam-envelope rule in Section~\ref{sec:rte} samples the CT across the full beam cross section. For this cohort, the longitudinal sampling interval was 0.5~mm. Adjacent sampling lines were at most 1~mm apart in $u$ and 1.5~mm apart in $z$. On each line, we accumulated density-weighted water-equivalent thickness from a common starting depth in the CT, including air between tissues. For comparison, the central-axis rule used the same cross section but located the entrance at the first point on the beam axis with $\mathrm{HU}>-1000$. Starting there, we accumulated water-equivalent thickness along the axis and placed the distal boundary where the thickness reached $1.15R_{\mathrm B}(E_0)+5~\mathrm{mm}$, where $R_{\mathrm B}$ is Bortfeld's range estimate in water\cite{bortfeld1997analytical}. We then extended the central-axis domain by 3~mm upstream and 15~mm distally.

Table~\ref{tab:domain49} compares the two rules for all 1080 beamlets in thoracic case 1THB002. Using the beam envelope reduced the maximum IDD error from 15.528\% to 4.028\%. MAE decreased for 382 beamlets and IDD error decreased for 795. The largest increases in the two metrics were 0.388 and 0.302 percentage points, respectively.

\begin{table}[!htbp]
\centering
\caption{Comparison of domain-selection rules for 1080 beamlets in thoracic case 1THB002. Both calculations used the 49-direction CSDA--FP model, the same Geant4 MC reference, and the official scoring protocol. All error measures are reported as percentages. Changing the longitudinal boundaries also changed the entrance position and the corresponding upstream air correction.}
\label{tab:domain49}
\small\renewcommand{\arraystretch}{1.15}
\begin{adjustbox}{max width=\linewidth}
\begin{tabular}{lrrrr}
\toprule
Domain rule & Mean MAE & Mean IDD error & IDD error P95 & Max. IDD error \\
\midrule
Central axis & 2.155 & 1.703 & 5.338 & 15.528 \\
Beam envelope & 1.829 & 0.830 & 1.784 & 4.028 \\
\bottomrule
\end{tabular}

\end{adjustbox}
\end{table}

We also increased the upstream and distal margins of the beam envelope to 23 and 55~mm, respectively, holding the spatial grid spacing, energy groups, directions, and transverse extent fixed. In 1THB002, we selected beamlets \texttt{B10\_R1\_L0}, \texttt{B11\_R7\_L0}, \texttt{B12\_R10\_L0}, and \texttt{B13\_R1\_L0} for their outlying IDD errors under the central-axis rule. For the two controls, we selected beamlet \texttt{B0\_R6\_L0} from both 1ABB006 and 1THB002. Across the six beamlets, the relative $L_2$ difference between doses on the native CT grid ranged from 0.289\% to 0.700\%, using the dose norm for the expanded domain as the denominator. The largest absolute changes in MAE and IDD error relative to MC were 0.0408 and 0.0253 percentage points, respectively.

\subsection{Dose errors in high-energy beamlets}
\label{app:residual-dose}

In 1THB002, the largest high-dose MAE for the CSDA--FP model was 5.219\%, observed for the 180.52~MeV beamlet \texttt{B0\_R5\_L0}. We held the longitudinal domain fixed within each of two sensitivity tests. When we increased the transverse half-width from 20 to 40~mm, MAE was 5.231\% at both widths. When we kept the angular window fixed and reduced the angular spacing from 30 to 15~mrad, MAE changed from 5.219\% to 5.234\%. The dose discrepancy persisted in both tests.

We compared the volume-integrated CSDA--FP and MC doses for three high-energy beamlets in this case, \texttt{B0\_R5\_L0}, \texttt{B1\_R11\_L1}, and \texttt{B33\_R14\_L0}. The ratio of CSDA--FP to MC dose ranged from 1.141 to 1.147 in the beam core defined by $r<10$~mm and from 0.079 to 0.100 in the periphery defined by $r\ge15$~mm. The nuclear halo of a proton pencil beam can deposit dose far from the beam axis\cite{gottschalk2015halo}. The model treats nuclear energy deposition as local. These comparisons do not quantify how much that approximation contributes to the peripheral dose discrepancy in patients.

\subsection{Auxiliary grid and Fourier-mode evolution}
\label{app:schrodinger-discretization}

Jin et al.\ derive the Fourier-mode decomposition and show how the spectral bounds of $H_1$ determine the region in which the solution can be recovered\cite{jin2024schrodingerization,jin2025inhomogeneous}.
We chose the recovery window as described in Section~\ref{sec:schrodinger}. For the physical block
$H_A=(A+A^\top)/2$ in the three-dimensional cases, we used the Gershgorin circle theorem\cite{gerschgorin1931}.
To obtain the weighted bound, we estimated the magnitudes of the off-diagonal entries using $K_{ij}=(|A_{ij}|+|A_{ji}|)/2$ for $i\ne j$, with $K_{ii}=0$.
For a positive weight vector $v$, the corresponding disc radius was $(Kv)_i/v_i$. Starting from the all-ones vector, we applied power iteration to the diagonally shifted nonnegative comparison matrix
and took the intersection of the spectral intervals obtained at successive iterations. For the one-dimensional cases, we also factored $-H_A$ without pivoting after a symmetric permutation. When all pivots were positive, we tightened the upper spectral bound for the physical block to zero.
With physical spectral bounds $[a,b]$ and $\beta=\|g\|_2/\sigma$, the lower and upper bounds after source coupling were
$(a-\sqrt{a^2+\beta^2})/2$ and $(b+\sqrt{b^2+\beta^2})/2$, respectively. We widened the interval slightly to allow for rounding.

On the interval $[p_{\min},p_{\max})$ defined in the main text, the initial condition was
\begin{equation}
 w(0,p)=y(0)e^{-p}\,
 \chi\!\left(\frac{p+6}{6}\right)
 \chi\!\left(\frac{p_{\max}-p}{6}\right),
 \qquad \chi(x)=I_{\min(1,\max(0,x))}(8,8),
 \label{eq:warped-initial}
\end{equation}
where $I_x$ denotes the regularized incomplete beta function. We propagated each mode with a Chebyshev--Bessel expansion\cite{talezer1984chebyshev}, using a relative truncation tolerance of $10^{-12}$.
For recovery, let $M$ be the largest absolute value of the real part of the physical components recovered by Eq.~\eqref{eq:recovery}.
We required both the largest absolute imaginary part of the combined solution and the largest absolute deviation of any pointwise window solution from the combined solution to be at most $a_{\rm tol}+r_{\rm tol}M$.
For the auxiliary scalar, we required the relative error with respect to $\sigma$ to be at most $r_{\rm tol}+a_{\rm tol}/|\sigma|$ for both the combined value and each pointwise value.
Unless otherwise specified, we used $a_{\rm tol}=10^{-10}$ and $r_{\rm tol}=10^{-3}$.

\subsection{1D solver validation}
\label{app:one-dimensional}

For abdominal case 1ABB006 and thoracic case 1THB002 in DoseRAD2026\cite{xiao2026doserad}, we selected ray R6 at four cardinal gantry angles and both energy layers, giving 16 beamlets with energies from 63.35 to 188.83~MeV. We used the grid column closest to the beam axis in the central-axis domain and retained only forward axial transport, with lateral transport and angular diffusion disabled. The depth step was 1~mm, the residual-range spacing was 0.25~mm, and the incident fluence was $1~\mathrm{proton/cm^2}$. We retained at most 10~mm of air beyond the last cell with density above $0.01~\mathrm{g/cm^3}$.

With $\Delta p=0.25$, we recovered the central-ray depth-dose profile at $T=\lceil c N_s\rceil$ for $c=0.5,1,1.5,2$, using a sparse direct steady-state solution of the same system as the reference.
At the final time $T=2N_s$, $\varepsilon_{\rm total}$ ranged from $1.71\times10^{-7}$ to $7.91\times10^{-7}$ across the 16 cases, with a median of $4.91\times10^{-7}$. The maximum $\varepsilon_T$ was $4.39\times10^{-14}$. For the highest-energy beamlet at 188.83~MeV, the total error at $T=566$ was $6.39\times10^{-7}$.

For the representative beamlet \texttt{1ABB006 B0\_R6\_L0} at $T=150$, runs on the same GPU with the same recovery tolerances gave $\varepsilon_{\rm total}$ values of $4.85\times10^{-7}$, $1.30\times10^{-10}$, and $6.47\times10^{-13}$ for $\Delta p=0.25,0.125,0.0625$, respectively.
The coarsest spacing, $\Delta p=0.5$, failed the same recovery checks. With the relative recovery tolerance relaxed to 0.1, the CPU run at this spacing gave a total error of $1.28\times10^{-4}$.

\subsection{3D solver validation}
\label{app:solver-config}

\begin{figure}[!htbp]
\centering
\includegraphics[width=\linewidth]{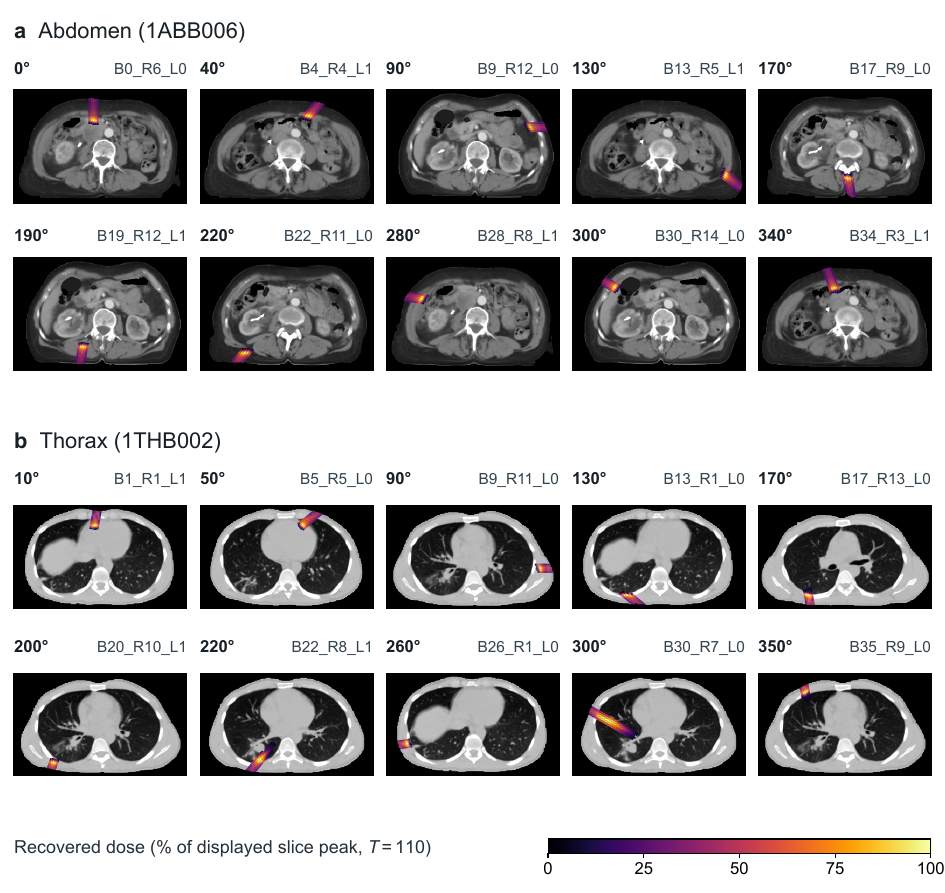}
\caption{Beamlet paths on CT and doses recovered at $T=110$ for the 20 low-energy beamlets, ordered by gantry angle within each case. Panel a shows abdominal case 1ABB006 and panel b shows thoracic case 1THB002. For each beamlet, the dose is shown on the central slice and normalized to its peak on that slice. CT and beamlet data are from SynthRAD2025 and DoseRAD2026\cite{thummerer2025synthrad,xiao2026doserad}.}
\label{fig:beamlet20_atlas}
\end{figure}

\paragraph{Beamlet selection and in-window scoring.}
Figure~\ref{fig:beamlet20_atlas} shows the 10 beamlets selected from each of cases 1ABB006 and 1THB002, one per $36^\circ$ gantry-angle sector. We fixed the choice of abdominal beamlet \texttt{B0\_R6\_L0} in advance. We ranked the remaining candidates by planned energy, energy layer, and incident direction and inspected their paths through tissue on CT. We gave priority to beamlets with energies of 40--78~MeV, at most 110 depth cells, and at most five million unknowns. In the $288^\circ$--$324^\circ$ sector of the thoracic case, no beamlet met all criteria. Among those meeting the tissue-path and depth criteria, we selected the beamlet with the fewest unknowns.

Table~\ref{tab:exp_design} lists the grids and output times. When cropping the transverse domain, we retained the original incident fluence within the window and imposed outflow conditions at its boundaries. For comparisons with MC using Eq.~\eqref{eq:mae-high}, we evaluated doses for CT voxels between the outermost cell centers and the window boundary by clamping the interpolation coordinates to the boundary cell centers. We set the predicted dose to zero wherever $\mathrm{HU}\le-1000$. Timings for the 20 beamlets included mode evolution, checkpoint reads and writes, solution recovery, and dose scoring. For high-energy beamlets that required multiple runs, we summed the algorithm runtimes across runs and recorded checkpoint reads and writes separately.

\paragraph{Recovery limits for high-energy beamlets.}
We ran 16 Gershgorin iterations with positive weights for the low-energy cohort, the fixed-window grid refinement, and the 110.48~MeV beamlet \texttt{1ABB006 B0\_R6\_L1}. The latter passed the recovery checks at $T=110$ and $T=119$ with $N_p=2200$ and $p_0=11.35$.
We used 128 iterations with positive weights for the beamlets at 161.40 and 180.52~MeV and 256 iterations for those at 133.37 and 165.96~MeV. For each beamlet, we constructed the grid for the later time and used it for both outputs. All eight outputs exceeded the window consistency tolerance of $10^{-3}$. Table~\ref{tab:highE_diagnostics} reports the candidate doses for diagnostic purposes only.

\begin{table}[!htbp]
\centering
\caption{Recovery diagnostics for high-energy beamlets on a $5\times5$ transverse grid with $\Delta p=0.125$. Window dispersion is the maximum deviation of the pointwise physical components from the combined least-squares solution across the recovery window, normalized by $M$. Incident energy $E_0$ is in MeV. The last two columns give the in-window high-dose MAE relative to MC as a percentage.}
\label{tab:highE_diagnostics}
\small\setlength{\tabcolsep}{4pt}
\begin{adjustbox}{max width=\linewidth}
\begin{tabular}{@{}llrrrrrrr@{}}
\toprule
Beamlet & $E_0$ & $p_0$ & $T$ & $\varepsilon_T$ & $\varepsilon_{\rm Sch}$ & Window dispersion & Steady-state MAE & Candidate MAE \\
\midrule
\texttt{1THB002 B22\_R8\_L0} & 133.37 & 19.40 & 110 & $1.92\times10^{-1}$ & $3.92\times10^{-3}$ & $1.32\times10^{-2}$ & 1.81 & 2.87 \\
 & & & 177 & $9.02\times10^{-5}$ & $3.73\times10^{-3}$ & $1.40\times10^{-2}$ & 1.81 & 1.85 \\
\texttt{1ABB006 B19\_R12\_L0} & 161.40 & 19.41 & 110 & $1.39\times10^{-1}$ & $1.47\times10^{-3}$ & $1.04\times10^{-2}$ & 1.88 & 2.25 \\
 & & & 171 & $9.43\times10^{-5}$ & $9.38\times10^{-4}$ & $1.25\times10^{-2}$ & 1.88 & 1.87 \\
\texttt{1THB002 B1\_R1\_L0} & 165.96 & 19.53 & 110 & $2.92\times10^{-1}$ & $1.85\times10^{-3}$ & $1.67\times10^{-2}$ & 3.80 & 4.96 \\
 & & & 177 & $3.11\times10^{-6}$ & $1.38\times10^{-3}$ & $1.11\times10^{-2}$ & 3.80 & 3.82 \\
\texttt{1THB002 B0\_R5\_L0} & 180.52 & 19.22 & 110 & $1.13\times10^{-1}$ & $2.98\times10^{-3}$ & $9.93\times10^{-3}$ & 5.13 & 5.05 \\
 & & & 167 & $3.08\times10^{-7}$ & $1.70\times10^{-3}$ & $8.79\times10^{-3}$ & 5.13 & 5.14 \\
\bottomrule
\end{tabular}
\end{adjustbox}
\end{table}

For the 161.40~MeV beamlet, we applied the dose map $R$ separately at each of the eight recovery-window grid points and used the dose from classical evolution at the same time as the reference.
At $T=110,171$, the weighted root mean square of the pointwise relative errors in the real part of the dose was 2.351\% and 1.529\%, respectively. After the least-squares fit across the window, the corresponding relative errors were 0.147\% and 0.094\%.
Across the two output times, the ratio of the norms of the imaginary parts at successive grid points ranged from 1.1325 to 1.1328, consistent with $e^{\Delta p}=1.13267$. Thus, individual grid points showed appreciable deviations even when the fitted dose had a small relative error.

To isolate the effect of auxiliary grid spacing, we considered the augmented system for the scalar equation $u'=-u+1,\ u(0)=0$ and evolved each mode by Hermitian eigendecomposition. We used the spectral enclosure and final time of the 161.40~MeV beamlet for one calculation and those of the 165.96~MeV beamlet for the other.
Halving the target $\Delta p$ from 0.125 reduced the window dispersion of the physical component in the two scalar calculations from $1.41\times10^{-2}$ and $1.74\times10^{-2}$ to $1.62\times10^{-5}$ and $1.58\times10^{-5}$, respectively.

\paragraph{Time convergence and transport discretization.}
For \texttt{1ABB006 B0\_R6\_L0}, we kept the grid spacing fixed at $(2,3,4)$~mm and enlarged the cross section to $27\times36$~$\mathrm{mm}^2$. Table~\ref{tab:sch_scales} distinguishes the finite-time error from the mode recovery error at three output times for the same window and auxiliary grid.
\begin{table}[!htbp]
\centering
\caption{Time convergence of the 49-direction forward scheme in the enlarged $55\times9\times9$ window. The calculation used $\Delta r=1$~mm, 58 energy groups, $\Delta p=0.125$, and $N_p=2079$. All three quantities are relative $L_2$ dose errors.}
\label{tab:sch_scales}
\small
\begin{tabular}{rrrr}
\toprule
$T$ & $\varepsilon_T$ & $\varepsilon_{\rm Sch}$ & $\varepsilon_{\rm total}$ \\
\midrule
55  & $3.29\times10^{-2}$ & $8.75\times10^{-7}$ & $3.29\times10^{-2}$ \\
83  & $1.18\times10^{-3}$ & $1.05\times10^{-6}$ & $1.18\times10^{-3}$ \\
110 & $6.62\times10^{-5}$ & $9.79\times10^{-7}$ & $6.63\times10^{-5}$ \\
\bottomrule
\end{tabular}
\end{table}

For the same beamlet, the full central-axis domain comprised $38\times19\times15$ cells. With 58 energy groups, the 26-direction, six-face upwind scheme had $N=16\,331\,640$ unknowns. Solving for the steady state group by group with preconditioned GMRES\cite{saad1986gmres} took 9.29~s.
The augmented system had a spectral upper bound of $5.52\times10^{-3}$. With $\Delta p=0.25$ and $T_{\max}=95$, the grid had $N_p=840$ and $p_0=1.62$. At $T=76$, the errors were $\varepsilon_T=1.33\times10^{-10}$ and $\varepsilon_{\rm total}=1.10\times10^{-7}$.
On the same full grid, the 49-direction higher-order forward scheme had an unweighted spectral upper bound of 0.181. A single classical forward-substitution sweep took 3.34~s. The two schemes differed in both the angular grid and the spatial discretization stencil.

\subsection{Sensitivity to transverse cropping}
\label{app:transverse-domain}

For beamlet \texttt{B0\_R6\_L0} from 1ABB006, we used the full $55\times19\times15$ beam-envelope window as the reference. We cropped only the cross section, keeping the grid spacing at $(2,3,4)$~mm with 49 directions and 58 energy groups. Each window retained the fraction of the original incident fluence falling within it. We restricted the full-window solution to the common region using physical coordinates and calculated relative $L_2$ differences for the 3D dose, the dose along the grid column closest to the beam axis, and the IDD over the common cross section. We normalized each difference by the $L_2$ norm of the corresponding reference quantity over the common region. Among the cross sections in Table~\ref{tab:crop}, $15\times15$ was the smallest for which all three differences were at most $0.1\%$. The results at this size came from the classical groupwise calculation. We completed the Schrödingerization evolution for only a subset of the modes at this size.

\begin{table}[!htbp]
\centering
\caption{Relative $L_2$ differences in classical steady-state dose over the common region, using the $55\times19\times15$ window as the reference. The central-ray dose met the $0.1\%$ criterion at every window size. The table reports the other two differences as percentages and the number of unknowns $N$ in millions.}
\label{tab:crop}
\small\renewcommand{\arraystretch}{1.15}
\begin{adjustbox}{max width=\linewidth}
\begin{tabular}{lrrrl}
\toprule
Cross section & $N$ & 3D dose difference & IDD difference over common region & 0.1\% criterion \\
\midrule
$9\times9$ & 12.661 & 0.61696 & 0.31213 & Fail \\
$11\times11$ & 18.914 & 0.36562 & 0.15287 & Fail \\
$13\times13$ & 26.416 & 0.15758 & 0.06301 & Fail \\
$15\times15$ & 35.170 & 0.05626 & 0.02055 & Pass \\
$17\times15$ & 39.859 & 0.01884 & 0.00693 & Pass \\
\bottomrule
\end{tabular}

\end{adjustbox}
\end{table}

\subsection{Quantum resources and recovery probability}
\label{app:register-resources}

The $55\times9\times9$ refinement within the fixed physical window used $N_p=4320$ (Table~\ref{tab:quantum_resources}). For the enlarged $55\times9\times9$ window at fixed spatial spacing (Appendix Table~\ref{tab:sch_scales}), $N=12\,661\,110$ and $N_p=2079$. Storing the full state explicitly as $(N+1)N_p$ double-precision complex numbers would require approximately 421~GB. Padding the system and auxiliary registers separately to powers of two would require 1~TiB. In the GPU simulations, we evolved the Fourier modes in batches.

\paragraph{Single-mode gate count.}
We used the first positive-frequency mode of the $55\times5\times5$ coarse grid on the fixed physical window. For the off-diagonal terms, we grouped each pair of coupled basis states by its address difference and by the bit value of the lower address at the least significant set bit of that difference. This gave 655 layers of disjoint pairs. In each dense layer, the pairs shared a reversible address shift, and we synthesized the multiplexed controlled rotations using the Walsh transform and a Gray code\cite{mottonen2004circuits}. In sparse layers, we applied individually address-controlled two-state gates. With all couplings retained, one step required $205\,921\,896$ CX gates.
Let $H_j$ denote the individual layers, including the diagonal term. In the commutator bound for the first-order product formula\cite{childs2021trotter}, we used products of operator norms to obtain the conservative upper bound $T^2\sum_{i<j}\|H_i\|_2\|H_j\|_2/r$. At $T=110$, $r=10\,569\,393$ steps suffice to bound the single-mode operator-norm error by $0.01$.

\paragraph{Joint projection probability.}
On the same coarse grid, the recovery window contained 9 points, with the first at $p_0=10.1383$. The discrete initial profile gave $G_{\mathcal W}=4.4225\times10^{-12}$. The independent finite-time reference gave $\|\psi_{\mathrm{ODE}}(110)\|_2/\sigma=0.028538$. Substitution into Eq.~\eqref{eq:proj-prob} gave $P_{\mathrm{phys}}\simeq3.60\times10^{-15}$. The relative $L_2$ error of the recovered fluence against this reference was $3.18\times10^{-7}$.

\subsection{Sample counts for ideal dose readout}
\label{app:reconstruction-readout}

For the 16 beamlets at cardinal gantry angles in Appendix~\ref{app:one-dimensional}, we constructed an ideal sampler from each beamlet's 3D MC dose. We assumed that the absolute total dose was known and sampled voxels independently with probabilities equal to their fractions of the total dose. Under a normal approximation to the binomial counts, achieving an expected high-dose MAE of $1\%$ in Eq.~\eqref{eq:mae-high} required $5.1\times10^6$--$2.4\times10^7$ samples.

For the depth-dose profile, let $K$ be the number of depth bins on the native CT grid, $p_k$ the fraction of the dose in bin $k$, and $p_{\max}=\max_k p_k$. We required the square root of the expected mean squared error across bins to be at most $1\%$ of the peak. The variance of the observed frequency in each bin is $p_k(1-p_k)/M$, giving the required sample count
\[
 M=\left\lceil \frac{1-\sum_{k=1}^K p_k^2}{K(0.01\,p_{\max})^2}\right\rceil .
\]
The beamlets had 493, 498, 520, or 547 depth bins and required $1.4\times10^4$ to $3.7\times10^5$ samples. These estimates assume direct sampling from the dose distribution. Quantum readout must also account for state preparation, postselection on the recovery window, and the map from amplitudes to dose, $d=R\psi$.

\end{document}